\documentclass[journal]{IEEEtran}

\IEEEoverridecommandlockouts

\usepackage[cmex10]{amsmath}
\usepackage{amssymb}

\usepackage{mdframed}

\usepackage{cases}
\usepackage{multirow}
\usepackage{empheq}
\usepackage{placeins}
\usepackage{siunitx}

\usepackage[noadjust]{cite}
\usepackage{verbatim}

\usepackage{algorithm}
\usepackage{algpseudocode}

\ifCLASSINFOpdf
\usepackage[pdftex]{graphicx}
\else
\usepackage[dvips]{graphicx}
\fi
\usepackage[caption=false,font=footnotesize]{subfig}

\usepackage{color}
\usepackage{multirow}

\usepackage{booktabs}

\usepackage[hyphens]{url}

\newtheorem{theorem}{Theorem}
\newtheorem{lemma}{Lemma}

\newtheorem{proposition}{Proposition}
\newtheorem{remark}{Remark}

\begin{document}
	
    \sloppy

    \title{Joint Optimization of Multi-Cell Representation and Flash Channels for Processing-in-Memory}
	
    \author{
		\IEEEauthorblockN{Donggyun Ryu, Yuval Cassuto, and Yongjune Kim}	\\		

    \thanks{
        This work has been submitted to the IEEE for possible publication. Copyright may be transferred without notice, after which this version may no longer be accessible.
        
        D. Ryu and Y. Kim are with the Department of Electrical Engineering, Pohang University of Science and Technology (POSTECH), Pohang 37673, South Korea (e-mail: \{dgryu, yongjune\}@postech.ac.kr). 
        Y. Cassuto is with the Viterbi Department of Electrical and Computer Engineering, Technion--Israel Institute of Technology, Haifa 32000, Israel (e-mail: ycassuto@ee.technion.ac.il).}
          
        }

    \maketitle
    	
    \begin{abstract}

    In flash-based processing-in-memory (PIM), practically useful quantization resolutions are typically realized by representing each operand jointly across multiple flash memory cells, since each cell provides only a limited quantization resolution.
    In this multi-cell representation, reconstruction distortion depends jointly on source quantization, index assignment, and the write/read margins.
    We formulate the multi-cell joint design problem under a reconstruction MSE criterion and develop an alternating optimization framework.
    Even with a fixed quantizer and index assignment, the write/read margin subproblem is generally nonconvex owing to the product-form multi-cell transition probabilities.
    We derive a first-order approximation based on dominant single-cell error events and express it using aggregated excess-distortion weights.
    The resulting surrogate separates across cells and is convex when these weights are nonnegative.
    This formulation enables closed-form cell-specific margin updates and a common margin solution characterized by one-dimensional root searches.
    We integrate these updates with channel-aware quantization and the binary switching algorithm into an alternating optimization procedure.
    Experiments on Gaussian source reconstruction, ResNet-18 image classification, and Llama 3.2-1B language modeling demonstrate substantial improvements in reconstruction quality and downstream inference robustness, particularly in noisy channel regimes.
    \end{abstract}  


    \section{Introduction}

    Data-intensive applications, including AI inference, signal processing, and scientific computing, place increasing demands on memory capacity and data-access efficiency~\cite{Mutlu2019processing,Shanbhag2019Shannon,Sebastian2020Memory}.
    Flash memory is attractive for these applications because of its high storage density.
    In conventional von Neumann architectures, however, repeated data transfers from flash memory to the processor can incur substantial latency and limit throughput because of bandwidth constraints~\cite{Lukken2021past, Boukhobza2025survey, Park2022flash}.
    To alleviate this bottleneck, flash-based processing-in-memory (PIM) enables computation directly within flash memory, reducing data movement between memory and processors~\cite{Chen2025REIS,Lue2019optimal,Hu2022ice}.
    At the same time, the pursuit of higher flash memory density poses reliability challenges.
    In particular, increasing the number of states per cell within a limited threshold-voltage window reduces the separation between adjacent states.
    The resulting tighter margins make reliable state discrimination more difficult in the presence of noise, charge leakage, and disturbance~\cite{Cai2017error}.

    We consider a flash-based PIM system in which the operands are stored as quantization levels, each programmed as a cell state. A read error then returns a different level and perturbs the operand directly, degrading the accuracy of downstream computations.
    A central challenge arises when the desired quantization resolution exceeds the number of states supported by one flash cell.
    Representing each operand jointly across $K$ cells, each with $L$ states, provides $M=L^K$ possible joint states.

    This representation involves three design choices: the quantizer determines the discretization and the reconstruction values, the index assignment maps these values to joint cell states, and the physical write/read settings determine the transition probabilities between those states.
    We parameterize the physical settings by the \emph{write/read margins}, which specify the relative placement of programmed state means and read reference levels.

    These three design choices are tightly coupled.
    A single-cell read error changes only one coordinate of the joint state, but its numerical impact depends on the reconstruction values assigned to the original and erroneous joint states.
    The same transition in one cell can therefore cause different numerical errors depending on the states of the remaining cells.
    The corresponding write/read margin should account for the aggregate distortion across these configurations, weighted by their occurrence probabilities.
    The finite threshold-voltage window further couples the margins within each cell: allocating more margin to one transition leaves less available for others.
    Thus, the index assignment should adapt to the channel transition probabilities, while the write/read margins should reflect the numerical consequences of that assignment.
    The quantizer influences both through the reconstruction values and their occurrence probabilities, motivating the joint optimization of all three components.
    
    We measure operand fidelity by the reconstruction mean squared error (MSE), consistent with prior distortion-oriented designs for memory systems~\cite{Mackin2022Optimised,Kim2019On,Kim2018Generalized,Oh2025quantizing}.
    We consider an error-correction-free operand path, in order to avoid redundancy, decoding overhead, and data movement associated with conventional error-correcting codes (ECCs)~\cite{Cai2017error,Chen2025REIS, Zhao2013ldpc}.
    Our aim is to limit numerical distortion in flash-based PIM through representation and channel design, rather than to guarantee bit-perfect recovery.
    Computation paths without an intervening conventional ECC-decoding stage have also been explored in prior flash-based PIM studies~\cite{Chen2025REIS,Oh2025quantizing, Hu2022ice}.

    Prior studies have investigated flash-channel optimization and source representation under different performance criteria.
    In~\cite{Kim2012Verify}, write/read margins have been optimized to minimize the raw bit error rate (BER) under Gray coding.
    Other studies have optimized write/read voltages to improve low-density parity-check (LDPC) decoding performance or maximize mutual information~\cite{Aslam2016read,Asmani2024write,Wang2014enhanced}.
    These approaches improve bit-level reliability without jointly optimizing the numerical representation of multi-cell operands.
    A complementary line of research has developed channel-aware quantization (CAQ) and index assignment methods, including pseudo-Gray coding, to minimize reconstruction distortion over noisy communication channels~\cite{Kurtenbach1969quantizing,Zeger1990pseudo,Farvardin1990study}.
    These methods, however, treat the channel transition probabilities as given rather than as design variables controlled by the write/read margins.
    More recently, the framework in~\cite{Oh2025quantizing} jointly optimizes quantization and write/read margins under an MSE criterion, but is restricted to a single-cell representation with a fixed index assignment.
    Thus, these studies do not address the joint optimization of the quantizer, the index assignment over $L^K$ joint states, and the write/read margins across multiple cells.

    In this paper, we formulate the multi-cell joint design problem under a reconstruction MSE criterion and develop an alternating optimization framework.
    A key analytical challenge is that the write/read margin subproblem is generally nonconvex even when the quantizer and index assignment are fixed, owing to the product-form multi-cell transition probabilities.
    To address this challenge, we derive a first-order approximation based on dominant single-cell error events.
    We express this approximation using aggregated excess-distortion weights and characterize its convexity.
    Each weight captures the numerical impact of a particular cell transition across the joint-state space, weighted by source probabilities.
    The resulting convex margin-allocation formulation separates across cells and admits closed-form updates parameterized by one Lagrange multiplier per cell.

    For index assignment, we derive the assignment-dependent distortion objective and corresponding per-value costs for the multi-cell flash channel, and use them in the binary switching algorithm (BSA)~\cite{Zeger1990pseudo}.
    We integrate this BSA-based update with CAQ and the proposed write/read margin updates into an alternating optimization framework that jointly designs all three components under a unified reconstruction MSE criterion.
    
    We evaluate the proposed framework through Gaussian source reconstruction and inference with pretrained ResNet-18~\cite{He2016deep} and Llama 3.2-1B models~\cite{Grattafiori2024llama}.
    The results demonstrate improved reconstruction quality and inference robustness without error correction or retraining, with particularly pronounced gains under noisy flash-channel conditions.

    The main contributions of this paper are summarized as follows.    
    \begin{itemize}
        \item We formulate a joint reconstruction MSE minimization problem for representing each operand using $M=L^K$ joint states across $K$ flash cells, each supporting $L$ states.
        The formulation captures the coupling among source quantization, index assignment, and multi-cell write/read margin design.

        \item We derive a first-order approximation of the nonconvex multi-cell write/read margin objective based on dominant single-cell error events.
        Using aggregated excess-distortion weights, we characterize its convexity and separability across cells.
        For the convex surrogate, we obtain closed-form cell-specific margin updates and characterize the common margin solution through monotone scalar equations.

        \item We develop an alternating optimization algorithm that integrates the proposed margin updates with CAQ and a BSA-based index assignment update formulated for the multi-cell reconstruction objective.
        The algorithm generates a monotonically non-increasing sequence of exact MSE values that converges to a finite limit.

        \item We validate the framework through Gaussian source reconstruction, pretrained \textit{ResNet-18} image classification, and \textit{Llama 3.2-1B} language modeling.
        The results demonstrate improved reconstruction quality and downstream inference robustness without error correction or retraining, with particularly pronounced gains in noisy flash-channel regimes.
    \end{itemize}

    The rest of this paper is organized as follows.
    Section~\ref{sec:system} introduces the system model and preliminaries. 
    Section~\ref{sec:main} presents the proposed joint optimization problem.
    Section~\ref{sec:results} presents numerical experiments. 
    Section~\ref{sec:conclusion} concludes.

    \section{System Model and Preliminaries}\label{sec:system}

    This section presents the system model, introduces the reconstruction distortion criterion, and reviews the two existing methods that we adopt for the quantizer and the index assignment.

    \subsection{System Model} \label{subsec:system_model}

    \begin{figure}
    \centering
    {\includegraphics[width=0.45\textwidth]{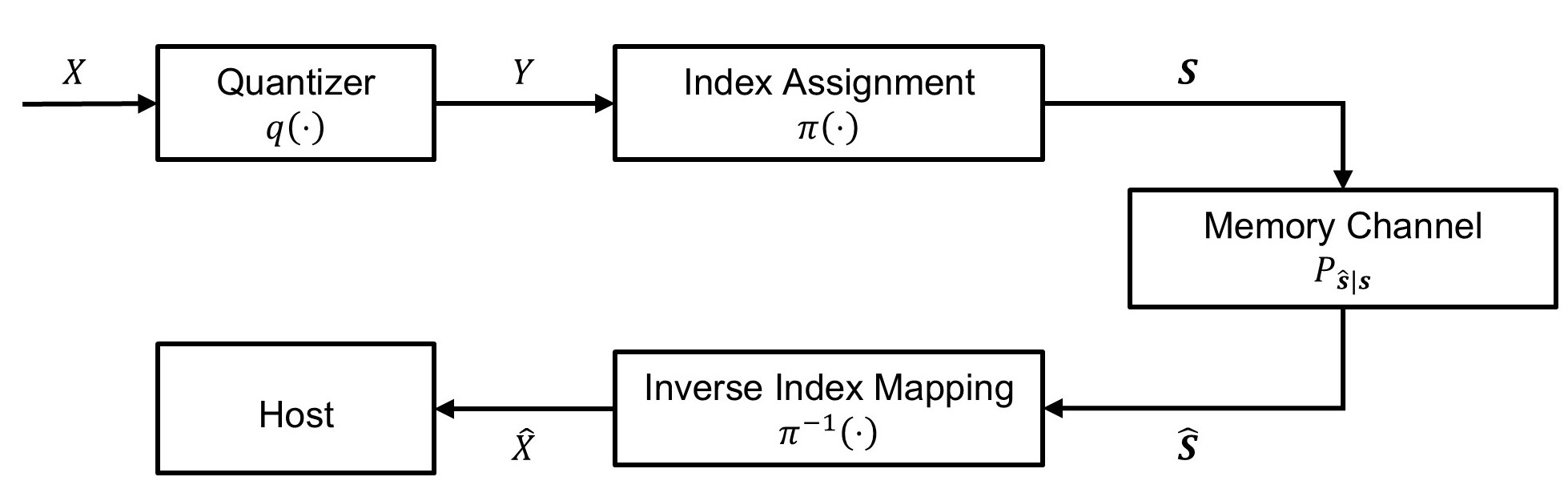}}
        \caption{System model for flash-based PIM systems.}
        \label{fig:system_model} 
    \vspace{-4mm}
    \end{figure}
    
    We consider storing each source value across $K$ flash memory cells, each supporting $L$ states, yielding $M=L^K$ possible joint cell states.
    The source is modeled as a continuous random variable $X$ with a probability density function $f_X(x)$.
    As shown in Fig.~\ref{fig:system_model}, $X$ is quantized using an $M$-level quantizer $q(x)$ according to 
    \begin{align}
        q(x)=v_i,\quad x\in(u_i,u_{i+1}], \quad i=1,\dots,M.
    \end{align}
    Here, $\mathbf{u}=(u_1,\ldots,u_{M+1})$ and $\mathbf{v}=(v_1,\ldots,v_M)$ denote the quantization-threshold and reconstruction-value vectors, respectively, while $\mathcal{V}=\{v_1,\ldots,v_M\}$ denotes the quantizer output alphabet.

    The quantized output $Y=q(X)\in \mathcal{V}$ is then mapped to a joint state of the $K$ flash cells.
    We denote the joint cell-state vector by $\mathbf{S}=(S_1,\dots,S_K)\in[L]^K$, where $[L]=\{1,\dots,L\}$ and $S_k$ denotes the state of the $k$-th cell. 
    A realization of $\mathbf{S}$ is denoted by $\mathbf{s}=(s_1,\dots,s_K)$. 
    For example, if state $1$ denotes the erase state, then $\mathbf{s}=(1,\dots,1)$ represents the case in which all $K$ cells are in the erase state. 
    The mapping from quantization intervals to joint cell states is described by a bijective index assignment function $\pi(\cdot)$, where, for notational simplicity, we label the $i$-th interval $(u_i,u_{i+1}]$ by its reconstruction value $v_i$ and write $\pi(v_i)\in[L]^K$ for the joint cell state assigned to it.

    Upon readout, the programmed state $\mathbf{S}=\pi(Y)$ is observed through the flash memory channel as a noisy state vector $\widehat{\mathbf{S}}\in[L]^K$.
    We assume that the channel noise is independent across cells, such that the joint transition probability factorizes as 
    \begin{equation} \label{eq:prob_factor}
    P_{\hat{\mathbf{s}}\mid\mathbf{s}} = \Pr\!\left(\widehat{\mathbf{S}}=\hat{\mathbf{s}}\mid \mathbf{S}=\mathbf{s}\right) = \prod_{k=1}^{K} P^{(k)}_{\hat{s}_k\mid s_k},
    \end{equation}
    where $P_{\hat{s}_k\mid s_k}^{(k)}$ denotes the transition probability of the $k$-th cell.
    The observed joint state $\widehat{\mathbf{S}}$ is then mapped through the inverse index assignment $\pi^{-1}(\cdot)$ to obtain the reconstructed value $\widehat{X}\in \mathcal{V}$.

    \begin{figure}
    \centering
    {\includegraphics[width=0.45\textwidth]{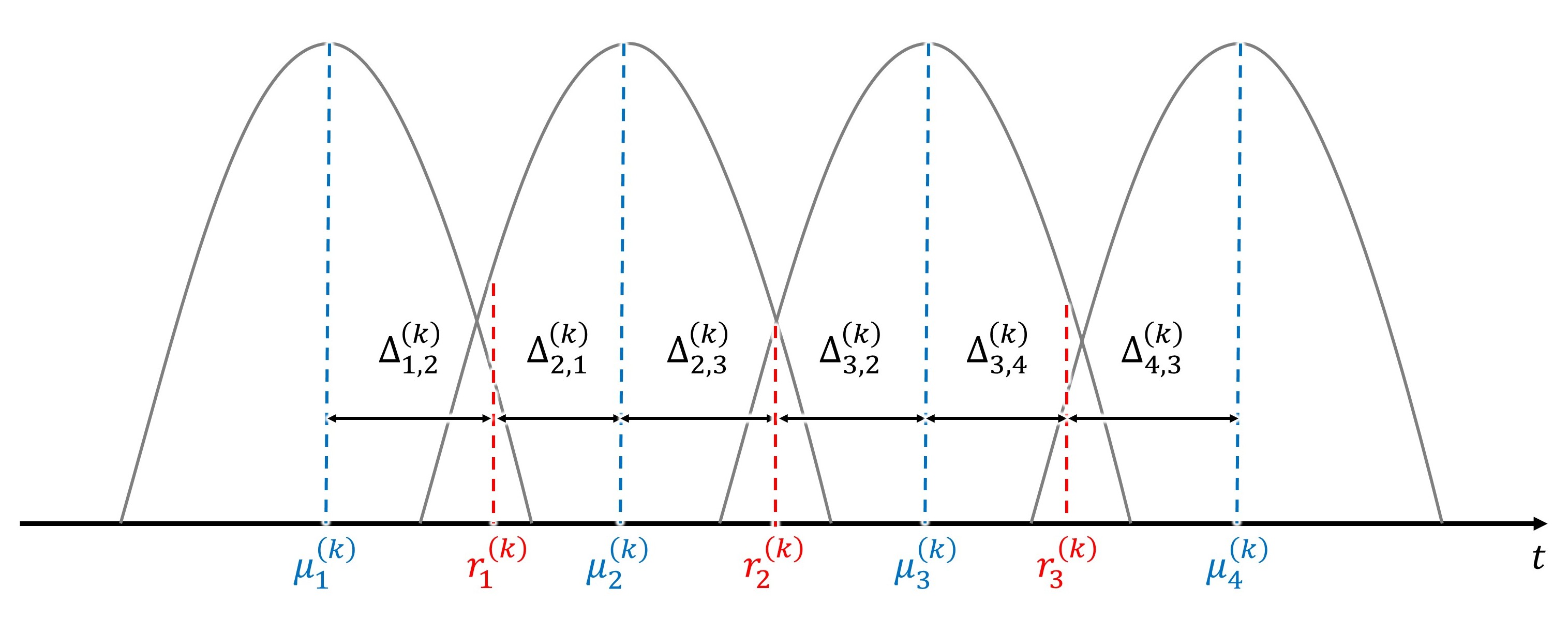}}
        \caption{Example of threshold voltage distribution in MLC $(L=4)$.}
        \label{fig:threshold_dist} 
    \vspace{-4mm}
    \end{figure}

    The Gaussian mixture model (GMM) is widely used to characterize the threshold voltage distribution of flash memory cells \cite{Cai2013threshold,Kim2012Verify,Wang2014enhanced}.
    The threshold voltage distribution $f^{(k)}_T(t)$ for $k$-th cell is given by
    \begin{align}
        f^{(k)}_T(t)&=\sum_{i=1}^{L}{\Pr(S_k=i)f^{(k)}_i(t)} \nonumber \\
        &=\sum_{i=1}^{L}\frac{\Pr(S_k=i)}{\sqrt{2\pi}\,\sigma^{(k)}_i}\exp\left({-\frac{\left(t-\mu^{(k)}_i\right)^2}{2\,(\sigma_i^{(k)})^2}}\right),
    \end{align}
    where $t$ denotes the threshold voltage and $f_i^{(k)}(t)$ is the Gaussian probability density function associated with state $i$ of the $k$-th cell, with mean $\mu_i^{(k)}$ and variance $(\sigma_i^{(k)})^2$.
    Throughout the paper, the superscript $(k)$ indexes the cell.
    
    In flash memory, the state means $\{\mu_i^{(k)}\}_{i=1}^{L}$ are controlled through the verify levels used in incremental step pulse programming (ISPP)~\cite{Suh1995A,Kim2012Verify}. 
    The read process is governed by the read reference levels $\{r_i^{(k)}\}_{i=1}^{L-1}$, where $r_i^{(k)}$ denotes the read reference between states $i$ and $i+1$ of the $k$-th cell.
    
    We define the \emph{write/read margins} as
    \begin{align}
    \Delta_{i,i+1}^{(k)}
    = r_i^{(k)}-\mu_i^{(k)}, \quad
    \Delta_{i,i-1}^{(k)}
    = \mu_i^{(k)}-r_{i-1}^{(k)},
    \end{align}
    which characterize the relative placement of the programmed state means and read reference levels.
    We collect the margins of the $k$-th cell into
    \begin{align}
        \boldsymbol{\Delta}^{(k)}
        =
        \big(
        \Delta_{i,i+1}^{(k)},
        \Delta_{i+1,i}^{(k)}
        \big)_{i=1}^{L-1}
        \in\mathbb{R}^{2(L-1)},
    \end{align}
    and define $\boldsymbol{\Delta}=\big(\boldsymbol{\Delta}^{(1)},\dots,\boldsymbol{\Delta}^{(K)}\big)$ to collect the write/read margins across all $K$ cells.
    
    Under the GMM, the dominant read errors correspond to transitions to adjacent states. 
    Accordingly, the per-cell transition probabilities can be approximated as
    \begin{align}
        P_{i+1\mid i}^{(k)}&\approx Q\left(\frac{\Delta^{(k)}_{i,i+1}}{\sigma_i^{(k)}}\right), \quad P_{i-1 \mid i}^{(k)}\approx Q\left(\frac{\Delta^{(k)}_{i,i-1}}{\sigma_i^{(k)}}\right) \nonumber \\
        P_{i\mid i}^{(k)}&\approx 1- P_{i+1\mid i}^{(k)} - P_{i-1 \mid i}^{(k)},
        \label{eq:adjacent_approx}
    \end{align}
    for interior states $i=2,\dots,L-1$, where  $Q(x)=\int_x^\infty(1/\sqrt{2\pi})\exp(-t^2/2)dt$. 
    For the boundary states $i=1$ and $i=L$, only one adjacent transition is possible; we set $P_{0|1}^{(k)}=P_{L+1|L}^{(k)}=0$ by convention. 
    Fig.~\ref{fig:threshold_dist} shows an example of the threshold voltage distribution for an MLC with $L=4$.

    \subsection{Reconstruction Distortion} \label{subsec:reconstruction_distortion}

    In flash-based PIM, stored values are directly used as numerical operands in downstream computations. 
    Hence, the impact of flash-channel errors depends not only on whether a cell state is read incorrectly, but also on the resulting numerical deviation of the reconstructed value.
    We therefore adopt the reconstruction MSE,
    \begin{align}
        \operatorname{MSE}
        \triangleq
        \mathbb{E}_{X,\widehat{X}}
        \left[(X-\widehat{X})^2\right], \label{eq:MSE}
    \end{align}
    as the distortion criterion, consistent with prior studies on memory systems~\cite{Mackin2022Optimised,Kim2019On,Kim2018Generalized, Oh2025quantizing}. 

    The reconstruction MSE can be expressed as follows~\cite{Kurtenbach1969quantizing}:
    \begin{align}
    \operatorname{MSE}
    &=
    \int_{-\infty}^{\infty} x^2 f_X(x)\,dx
    \nonumber\\
    &-2\sum_{j=1}^{M} v_j
    \sum_{i=1}^{M}
    P_{\pi(v_j)\mid\pi(v_i)}
    \int_{u_i}^{u_{i+1}} x f_X(x)\,dx
    \nonumber\\
    &+\sum_{j=1}^{M} v_j^2
    \sum_{i=1}^{M}
    P_{\pi(v_j)\mid\pi(v_i)}
    \int_{u_i}^{u_{i+1}} f_X(x)\,dx,
    \label{eq:MSE_quant}
    \end{align}
    where $P_{\pi(v_j)\mid\pi(v_i)}$ denotes the joint cell-state transition probability from $\mathbf{s} = \pi(v_i)$ to $\hat{\mathbf{s}} = \pi(v_j)$. 
    As shown in~\eqref{eq:adjacent_approx}, the transition probabilities depend on the write/read margins $\boldsymbol{\Delta}$.
    Therefore, the reconstruction MSE in~\eqref{eq:MSE_quant} depends jointly on the index assignment $\pi(\cdot)$, the quantizer parameters $\mathbf{u}, \mathbf{v}$, and the write/read margins $\boldsymbol{\Delta}$.

    \subsection{Channel-Aware Quantization}\label{subsec:caq}

    The Lloyd--Max quantizer~\cite{Lloyd1982least,Max1960quantizing} minimizes the reconstruction MSE for a noiseless channel, but does not account for channel errors.
    Channel-aware quantization (CAQ)~\cite{Kurtenbach1969quantizing} extends this principle by incorporating the channel transition probabilities into the quantizer design.
    For fixed index assignment $\pi(\cdot)$ and the channel transition probabilities $P_{\pi(v_j)|\pi(v_i)}$, CAQ aims to minimize \eqref{eq:MSE_quant} by jointly optimizing $\mathbf{v}$ and $\mathbf{u}$, as given in~\cite{Kurtenbach1969quantizing}:
    \begin{align}
    &v_j=\frac{\sum_{i=1}^M P_{\pi(v_j)\mid\pi(v_i)}\int_{u_i}^{u_{i+1}} x f_X(x)dx}{\sum_{i=1}^M P_{\pi(v_j)\mid\pi(v_i)}\int_{u_i}^{u_{i+1}}f_X(x)dx}, \label{eq:non_uniform_value}
    \\
    &u_j=\frac{1}{2}\cdot\frac{\sum_{k=1}^M v_k^2\left(P_{\pi(v_k)\mid\pi(v_j)}-P_{\pi(v_k)\mid\pi(v_{j-1})}\right)}{\sum_{k=1}^M v_k\left(P_{\pi(v_k)\mid\pi(v_j)}-P_{\pi(v_k)\mid\pi(v_{j-1})}\right)},
    \label{eq:non_uniform_threshold}
    \end{align}
    for $j=2,\dots,M$. 
    Note that $u_1$ and $u_{M+1}$ are fixed to $-\infty$ and $\infty$, respectively.
    These conditions generalize the centroid and nearest-neighbor conditions of Lloyd--Max quantization to noisy channels and reduce to them in the noiseless case.
    Since \eqref{eq:non_uniform_value} and \eqref{eq:non_uniform_threshold} are coupled through $\mathbf{u}$ and $\mathbf{v}$, we alternately update the reconstruction values and thresholds until the MSE in \eqref{eq:MSE_quant} converges.

    For uniform quantization, \cite{Kurtenbach1969quantizing} considers a symmetric source distribution and a quantizer centered at zero. 
    Since we do not assume that $f_X$ is symmetric, we use a shifted uniform quantizer parameterized by the interval $\eta>0$ and center offset $u_c$:
    \begin{align}
    v_i &= u_c + \left(i-\frac{M+1}{2}\right)\eta, \qquad i=1,\dots,M, \label{eq:uniform_value_shifted}\\
    u_i &= u_c + \left(i-1-\frac{M}{2}\right)\eta, \qquad i=2,\dots,M,
    \label{eq:uniform_threshold_shifted}
    \end{align}
    with $u_1=-\infty$ and $u_{M+1}=\infty$. 
    Here, $u_c=\frac{1}{M}\sum_{i=1}^{M}v_i$ denotes the center of the reconstruction grid.
    Under this parameterization, the MSE in \eqref{eq:MSE_quant} depends on the quantizer only through $(\eta,u_c)$.
    We therefore obtain $(\eta,u_c)$ by applying gradient descent to the MSE with respect to these two parameters.    
    In what follows, we refer to the alternating updates of $\mathbf{v}$ and $\mathbf{u}$ according to \eqref{eq:non_uniform_value} and \eqref{eq:non_uniform_threshold} as \emph{non-uniform CAQ}, and to the gradient-descent optimization of $(\eta,u_c)$ under the parameterization in \eqref{eq:uniform_value_shifted} and \eqref{eq:uniform_threshold_shifted} as \emph{uniform CAQ}.

    \subsection{Binary Switching Algorithm for Index Assignment}    \label{subsec:bsa}

    In a quantized system operating over a noisy channel, the index assignment specifies a bijection between the reconstruction values and channel symbols.
    Even when the quantizer and channel are fixed, different assignments can result in different reconstruction distortions because a channel error may map the transmitted symbol to different reconstruction values depending on the assignment.
    Finding the globally optimal assignment generally requires searching over all $M!$ possible bijections.
    The optimal index assignment problem can be formulated as a quadratic assignment problem and is NP-hard~\cite{Wu2011computation}.
    
    BSA~\cite{Zeger1990pseudo} provides a practical local-search approach to this problem.
    Starting from an initial assignment, BSA orders the reconstruction values according to their current contributions to the distortion.
    For each reconstruction value in this order, the algorithm evaluates swapping its assigned channel symbol with that assigned to every other reconstruction value, and accepts the swap that yields the largest distortion reduction.
    Whenever a swap is accepted, the distortion contributions are recomputed and the search restarts.
    The procedure terminates when no pairwise swap can further reduce the distortion.
    Because each accepted swap strictly decreases the objective and the number of possible assignments is finite, BSA terminates at an assignment that is locally optimal with respect to pairwise swaps.

    \section{Proposed Joint Optimization}\label{sec:main}

    This section develops a framework for jointly optimizing the quantizer, index assignment, and multi-cell write/read margins.
    Based on the reconstruction MSE in~\eqref{eq:MSE_quant}, we formulate the joint design problem as
    \begin{align} \label{eq:problem_formulation} 
    \underset{\pi(\cdot),\mathbf{u}, \mathbf{v},\boldsymbol{\Delta}}{\text{minimize}} 
    ~~&~~ \operatorname{MSE}( \pi,\mathbf{u},\mathbf{v}, \boldsymbol{\Delta}) \nonumber  \\ 
    \text{subject to} 
    ~&~ \| \boldsymbol{\Delta}^{(k)} \|_1 \leq W, 
    \quad k=1,\dots,K  \nonumber \\ 
    ~&~ \boldsymbol{\Delta} \succeq \mathbf{0},
    \end{align}
    where $W$ denotes the width of the available threshold-voltage window, and $\boldsymbol{\Delta}\succeq\mathbf{0}$ imposes componentwise nonnegativity, i.e., $\Delta_{i,j}^{(k)}\geq0$ for all $k$ and all adjacent state pairs $(i,j)$ with $|i-j|=1$.

   The first constraint in~\eqref{eq:problem_formulation} follows from the finite threshold-voltage range of each flash cell.
    Specifically, the state means satisfy $\mu_L^{(k)}-\mu_1^{(k)}\leq W$, and 
    \begin{align}
    \mu_L^{(k)}-\mu_1^{(k)}
    =
    \sum_{i=1}^{L-1}
    \left(
    \Delta_{i,i+1}^{(k)}
    +
    \Delta_{i+1,i}^{(k)}
    \right).\nonumber
    \end{align}
    Under the nonnegativity constraint, the right-hand side equals
    $\|\boldsymbol{\Delta}^{(k)}\|_1$, yielding the per-cell voltage-window constraint.

    The following lemma isolates the part of the reconstruction MSE that depends on the index assignment and write/read margins.

    \begin{lemma}\label{lem:MSE_decomp}
    The reconstruction MSE in \eqref{eq:MSE} admits the decomposition
    \begin{align}
    \operatorname{MSE}=\mathbb{E}\!\left[(X-\mathbb{E}[X\mid Y])^2\right] + J(\boldsymbol{\Delta},\pi,\mathbf{u},\mathbf{v}),
    \label{eq:MSE_decomp}
    \end{align}
    where 
    \begin{align}
    J(\boldsymbol{\Delta},\pi,\mathbf{u},\mathbf{v}) \triangleq \sum_{i=1}^{M}p_Y(v_i)\sum_{j=1}^{M}P_{\pi(v_j)\mid\pi(v_i)}(\tilde{x}_i-v_j)^2,
    \label{eq:J_def}
    \end{align}
    with $p_Y(v_i)=\int_{u_i}^{u_{i+1}} f_X(x)\,dx$ and $\tilde{x}_i\triangleq\mathbb{E}[X\mid Y=v_i]$.
    \end{lemma}
    \begin{IEEEproof}
    The proof is given in Appendix~\ref{appendix:proof_MSE_decomp}.
    \end{IEEEproof}

    For a fixed source distribution, the first term in \eqref{eq:MSE_decomp} is determined solely by the quantization partition $\mathbf{u}$ and is independent of the reconstruction values $\mathbf{v}$, the index assignment $\pi(\cdot)$, and the write/read margins $\boldsymbol{\Delta}$.    
    The second term depends on $\mathbf{u}$ through $p_Y(v_i)$ and $\tilde{x}_i$, on $\mathbf{v}$ through $v_j$, and on $\pi(\cdot)$ and $\boldsymbol{\Delta}$ through $P_{\pi(v_j)\mid\pi(v_i)}$.
    Specifically, $\pi(\cdot)$ determines the joint states $\mathbf{s}=\pi(v_i)$ and $\hat{\mathbf{s}}=\pi(v_j)$, while $\boldsymbol{\Delta}$ determines the per-cell transition probabilities in~\eqref{eq:adjacent_approx}.
    
    The optimization problem of \eqref{eq:problem_formulation} is nonconvex even when the channel transition probabilities are fixed, because quantizer design is generally nonconvex and index assignment is combinatorial.
    Optimizing the write/read margins introduces an additional nonconvexity, since the joint transition probabilities in~\eqref{eq:J_def} have the product form in~\eqref{eq:prob_factor}.
    Moreover, $J(\boldsymbol{\Delta}, \pi, \mathbf{u},\mathbf{v})$ couples the quantizer parameters $(\mathbf{u},\mathbf{v})$, the index assignment $\pi(\cdot)$, and the write/read margins $\boldsymbol{\Delta}$.
    To address these challenges, we derive a tractable update for the write/read margins, use $J(\boldsymbol{\Delta}, \pi, \mathbf{u},\mathbf{v})$ to formulate the assignment-dependent objective for BSA, and combine these updates with CAQ in an alternating optimization algorithm.

    \subsection{Write/Read Margin Optimization} \label{subsec:write_read_opt}

    For fixed quantizer parameters $(\mathbf{u},\mathbf{v})$ and index assignment $\pi(\cdot)$, we optimize the write/read margins $\boldsymbol{\Delta}$ by minimizing $J(\boldsymbol{\Delta};\pi,\mathbf{u},\mathbf{v})$. 
    This objective is nonconvex in $\boldsymbol{\Delta}$ because the joint transition probability is a product of per-cell transition probabilities. 
    We derive a tractable first-order approximation by retaining the dominant single-cell error events. 
    For a joint state $\mathbf{s}\in[L]^K$, define its adjacent-state neighborhood as \begin{align} \mathcal{N}(\mathbf{s}) \triangleq \left\{ \hat{\mathbf{s}}\in[L]^K: |\hat{s}_k-s_k|\leq 1,\ \forall k\in[K] \right\}. \label{eq:neighbor_set} \end{align} 
    For $\mathbf{s},\hat{\mathbf{s}}\in[L]^K$, define the set of cells in which the two joint states differ as 
    \begin{align} 
    \mathcal{E}(\mathbf{s},\hat{\mathbf{s}}) \triangleq \left\{ k\in[K]:s_k\neq\hat{s}_k \right\}, \label{eq:error_index_set} 
    \end{align} 
    and define 
    \begin{align} \gamma_{\mathbf{s},\hat{\mathbf{s}}} \triangleq \left( \mathbb{E}\!\left[ X\mid Y=\pi^{-1}(\mathbf{s})  \right] - \pi^{-1}(\hat{\mathbf{s}}) \right)^2. \label{eq:gamma_def}  
    \end{align} 
    Thus, for $\mathbf{s}=\pi(v_i)$ and $\hat{\mathbf{s}}=\pi(v_j)$, we have $\gamma_{\mathbf{s},\hat{\mathbf{s}}}=(\tilde{x}_i-v_j)^2$, which is the squared distance between the centroid of the programmed $\mathbf{s}$ and the reconstruction value of the read $\hat{\mathbf{s}}$.

    \begin{proposition} \label{prop:write_read_margins_opt_approx} 
    Let 
    \begin{align} 
    \epsilon \triangleq \max_{\substack{ k\in[K],\,m,\hat{m}\in[L]\\ |\hat{m}-m|=1}} P_{\hat{m}\mid m}^{(k)} \label{eq:epsilon_def} 
    \end{align} 
    denote the largest adjacent-state error probability among all cells. 
    For fixed $(\pi,\mathbf{u},\mathbf{v})$, 
    \begin{align} 
    J(\boldsymbol{\Delta};\pi, \mathbf{u},\mathbf{v}) &= J_0(\mathbf{u},\mathbf{v}) + \widetilde{J} (\boldsymbol{\Delta};\pi, \mathbf{u},\mathbf{v}) + \mathcal{O}(\epsilon^2), \label{eq:write_read_obj} 
    \end{align}
    where 
    \begin{align} 
    J_0(\mathbf{u},\mathbf{v}) \triangleq \sum_{i=1}^{M} p_Y(v_i)(\tilde{x}_i-v_i)^2 \label{eq:J0_def} \end{align} 
    is independent of $\boldsymbol{\Delta}$, and 
    \begin{align} 
    \widetilde{J}(\boldsymbol{\Delta};\pi,\mathbf{u},\mathbf{v})
    &\triangleq \sum_{\mathbf{s}\in[L]^K} p_Y\!\left(\pi^{-1}(\mathbf{s})\right)
    \nonumber\\
    &\quad \cdot \sum_{\substack{\hat{\mathbf{s}}\in\mathcal{N}(\mathbf{s})\\ |\mathcal{E}(\mathbf{s},\hat{\mathbf{s}})|=1}}
    Q\!\left(\frac{\Delta^{(k')}_{s_{k'},\hat{s}_{k'}}}{\sigma^{(k')}_{s_{k'}}}\right)
    \left(\gamma_{\mathbf{s},\hat{\mathbf{s}}}-\gamma_{\mathbf{s},\mathbf{s}}\right).\label{eq:single_cell_objective} 
    \end{align}     
    Here, $k'$ is the unique element of $\mathcal{E}(\mathbf{s},\hat{\mathbf{s}})$ when $|\mathcal{E}(\mathbf{s},\hat{\mathbf{s}})|=1$. 
    \end{proposition}
    \begin{IEEEproof}
        The proof is given in Appendix~\ref{appendix:proof_write_read}.
    \end{IEEEproof}

    Since $J_0(\mathbf{u},\mathbf{v})$ is independent of $\boldsymbol{\Delta}$, minimizing $J(\boldsymbol{\Delta};\pi,\mathbf{u},\mathbf{v})$ to first order in $\epsilon$ reduces to minimizing $\widetilde{J}(\boldsymbol{\Delta};\pi,\mathbf{u},\mathbf{v})$. 
    Each term in \eqref{eq:single_cell_objective} corresponds to a single-cell error from $\mathbf{s}$ to $\hat{\mathbf{s}}$. It is weighted by both the error probability $Q(\Delta^{({k'})}_{s_{k'},\hat{s}_{k'}}/\sigma^{({k'})}_{s_{k'}})$ and the excess distortion $\gamma_{\mathbf{s},\hat{\mathbf{s}}} -\gamma_{\mathbf{s},\mathbf{s}}$, which measures the additional reconstruction error relative to a correct read. 
    Thus, unlike a BER-oriented criterion based on bit-level error consequences, \eqref{eq:single_cell_objective} weights each transition according to its numerical impact on the reconstructed value. 
    For fixed $(\pi,\mathbf{u},\mathbf{v})$, $\gamma_{\mathbf{s},\hat{\mathbf{s}}}$ does not depend on $\boldsymbol{\Delta}$.
    
    The $\mathcal{O}(\epsilon^2)$ remainder collects the contributions of events in which two or more cells are misread. 
    We neglect this remainder and use $\widetilde{J}(\boldsymbol{\Delta};\pi,\mathbf{u},\mathbf{v})$ as the surrogate objective for updating the write/read margins.

    \begin{remark}[Sufficient Convexity Condition] \label{remark:convex_condition} 
    The surrogate objective in \eqref{eq:single_cell_objective} is convex in $\boldsymbol{\Delta}$ if 
    \begin{align} 
    \gamma_{\mathbf{s},\hat{\mathbf{s}}} \geq \gamma_{\mathbf{s},\mathbf{s}} \label{eq:convexity_condition} 
    \end{align} 
    for every $\mathbf{s}\in[L]^K$ and every $\hat{\mathbf{s}}\in\mathcal{N}(\mathbf{s})$ with $|\mathcal{E}(\mathbf{s},\hat{\mathbf{s}})|=1$. 
    Indeed, $Q(x)$ is convex for $x\geq0$, and \eqref{eq:convexity_condition} makes every coefficient multiplying a $Q$-function nonnegative. 
    The condition requires the reconstruction value associated with a correct read to be no farther from the conditional bin centroid than any value associated with an adjacent erroneous read. 
    In particular, it holds automatically when $v_i=\tilde{x}_i$ for all $i$. 
    \end{remark}

    Although the surrogate objective in~\eqref{eq:single_cell_objective} is expressed as a sum over joint-state transitions, every retained transition differs in exactly one cell.
    Hence, each term can be associated with a unique cell $k$ and a directed adjacent-state transition $(i,j)$.
    Define the set of directed adjacent-state transitions as
    \begin{align}
    \mathcal{A}
    \triangleq
    \left\{
    (i,j)\in[L]^2:|i-j|=1
    \right\},
    \label{eq:directed_edge_set}
    \end{align}
    which contains $2(L-1)$ elements.    
    For $\mathbf{s}\in[L]^K$ with $s_k=i$ and $(i,j)\in\mathcal{A}$, define
    \begin{align}
    \mathbf{s}^{(k:i\to j)}
    \triangleq
    \left(
    s_1,\dots,s_{k-1},j,s_{k+1},\dots,s_K
    \right),
    \label{eq:state_transition}
    \end{align}
    i.e., the joint state obtained when the $k$th cell undergoes the transition $i\to j$.
    For each cell $k$ and directed transition $(i,j)\in\mathcal{A}$, define the aggregated excess-distortion weight as
    \begin{align}
    c_{i,j}^{(k)}
    \triangleq \sum_{\substack{\mathbf{s}\in[L]^K\\ s_k=i}}
    p_Y\!\left(\pi^{-1}(\mathbf{s})\right)
    \left(\gamma_{\mathbf{s},\mathbf{s}^{(k:i\to j)}} - \gamma_{\mathbf{s},\mathbf{s}}\right).
    \label{eq:agg_weight}
    \end{align}
    Thus, $c_{i,j}^{(k)}$ aggregates, over all joint states whose $k$th
    component is $i$, the probability-weighted excess distortion associated
    with the transition $i\to j$ in cell $k$.
    
    Grouping the terms in~\eqref{eq:single_cell_objective} according to their cell and directed transition yields
    \begin{align}
    \widetilde{J}
    (\boldsymbol{\Delta};\pi,\mathbf{u},\mathbf{v}) = \sum_{k=1}^{K} \sum_{(i,j)\in\mathcal{A}} c_{i,j}^{(k)} Q\left(
    \frac{\Delta_{i,j}^{(k)}}{\sigma_i^{(k)}}\right).
    \label{eq:modified_objective}
    \end{align}
    Under the condition in Remark~\ref{remark:convex_condition}, $c_{i,j}^{(k)}\geq0$ for all $k$ and $(i,j)\in\mathcal{A}$, and hence \eqref{eq:modified_objective} is convex in $\boldsymbol{\Delta}$.
    Moreover, the objective is separable across cells: the $k$th term depends only on $\boldsymbol{\Delta}^{(k)}$, and the corresponding voltage-window and nonnegativity constraints also involve only $\boldsymbol{\Delta}^{(k)}$.
    Therefore, the write/read margins can be optimized separately for each cell.
    For each cell, the update allocates its voltage window $W$ among the $2(L-1)$ directed adjacent-state transitions according to their aggregated excess-distortion weights.

    \begin{theorem} [Optimal Margin] \label{thm:write_read_margins_opt}
    Suppose that the condition in Remark~\ref{remark:convex_condition} holds.
    For each cell $k$ with at least one positive weight $c^{(k)}_{i,j}$, the optimal margins are given by    
    \begin{align}
    \Delta_{i,j}^{(k)\star}
    =
    \begin{cases}
    \displaystyle
    \sigma_i^{(k)}
    \sqrt{2\left[\ln\frac{c_{i,j}^{(k)}}{\lambda^{(k)}\sigma_i^{(k)}}\right]_+},
    & c_{i,j}^{(k)}>0,\\
    0,
    & c_{i,j}^{(k)}=0,
    \end{cases}
    \label{eq:water_filling_sol}
    \end{align}
    for $(i,j)\in\mathcal{A}$, where $[x]_+\triangleq\max\{x,0\}$.
    The Lagrange multiplier $\lambda^{(k)}>0$ is chosen such that  $\sum_{(i,j)\in\mathcal{A}} \Delta_{i,j}^{(k)\star} = W$. 
    \end{theorem}    
    \begin{IEEEproof}
    The proof is given in Appendix~\ref{appendix:proof_write_read_KKT}.
    \end{IEEEproof}

    The solution in \eqref{eq:water_filling_sol} exhibits a thresholding behavior.
    A directed adjacent-state transition $(i,j)$ is assigned a positive margin if and only if $c_{i,j}^{(k)}>\lambda^{(k)}\sigma_i^{(k)}$. 
    For such a transition, the allocated margin increases with the square root of the logarithm of $c_{i,j}^{(k)}/(\lambda^{(k)}\sigma_i^{(k)})$.

    In practice, using the same write/read margins for all cells can simplify implementation and reduce calibration overhead.
    We may therefore impose the common margin constraint
    \begin{align}
    \boldsymbol{\Delta}^{(1)} = \cdots = \boldsymbol{\Delta}^{(K)} \triangleq \boldsymbol{\Delta}^{\mathrm{com}},
    \label{eq:shared_policy_constraint}
    \end{align}
    where $\boldsymbol{\Delta}^{\mathrm{com}} = \big(\Delta_{i,i+1}^{\mathrm{com}},\Delta_{i+1,i}^{\mathrm{com}}\big)_{i=1}^{L-1}$ denotes the common vector of write/read margins.
    Under this constraint, the $K$ per-cell voltage-window constraints reduce to $\|\boldsymbol{\Delta}^{\mathrm{com}}\|_1\leq W$, and the surrogate objective in~\eqref{eq:modified_objective} becomes
    \begin{align}
    \widetilde{J}\big(\boldsymbol{\Delta}^{\mathrm{com}};\pi,\mathbf{u},\mathbf{v}\big)
    =
    \sum_{k=1}^{K}\sum_{(i,j)\in\mathcal{A}}c_{i,j}^{(k)}Q\!\left(\frac{\Delta_{i,j}^{\mathrm{com}}}{\sigma_i^{(k)}}
    \right).
    \label{eq:shared_objective}
    \end{align}
    Thus, $\Delta_{i,j}^{\mathrm{com}}$ is the common margin assigned to the directed adjacent-state transition $i\to j$ in every cell.

    \begin{theorem}[Common Margin]
    \label{thm:shared_water_filling}
    Suppose that the condition in Remark~\ref{remark:convex_condition} holds and that there is at least one positive weight $c_{i,j}^{(k)}$.
    For each $(i,j)\in\mathcal{A}$ satisfying $\lambda < \sum_{k=1}^{K} \frac{c_{i,j}^{(k)}}{\sigma_i^{(k)}\sqrt{2\pi}}$, 
    the optimal common margin $\Delta_{i,j}^{\mathrm{com}\star}$ is the unique positive solution of
    \begin{align}
    \sum_{k=1}^{K}
    \frac{c_{i,j}^{(k)}}{\sigma_i^{(k)}}
    \phi\!\left(
    \frac{\Delta_{i,j}^{\mathrm{com}}}
    {\sigma_i^{(k)}}
    \right)
    =
    \lambda,
    \label{eq:shared_active}
    \end{align}
    where $\phi(x)\triangleq(1/\sqrt{2\pi})\exp(-x^2/2)$.
    For all remaining transitions, $\Delta_{i,j}^{\mathrm{com}\star}=0$.
    The Lagrange multiplier $\lambda>0$ is uniquely chosen to satisfy
    \begin{align}
    \sum_{(i,j)\in\mathcal{A}} \Delta_{i,j}^{\mathrm{com}\star} = W.
    \label{eq:shared_budget_equality}
    \end{align}

    In the homogeneous case, where $\sigma_i^{(k)}=\sigma$ for all $i$ and $k$, define $\bar{c}_{i,j}\triangleq\sum_{k=1}^{K}c_{i,j}^{(k)}$.
    The optimal common margins are then given by
    \begin{align}
    \Delta_{i,j}^{\mathrm{com}\star}
    =
    \begin{cases}
    \displaystyle
    \sigma
    \sqrt{
    2\left[
    \ln\frac{\bar{c}_{i,j}}
    {\lambda\sigma\sqrt{2\pi}}
    \right]_+
    },
    & \bar{c}_{i,j}>0,\\[2mm]
    0,
    & \bar{c}_{i,j}=0,
    \end{cases}
    \label{eq:shared_homog_sol}
    \end{align}
    for $(i,j)\in\mathcal{A}$.
    
    \end{theorem}
    
    \begin{IEEEproof}
    The proof is given in Appendix~\ref{appendix:proof_shared_KKT}.
    \end{IEEEproof}

    For heterogeneous noise variances, each positive common margin can be computed by a one-dimensional root search in~\eqref{eq:shared_active} for a fixed $\lambda$, which is chosen to satisfy \eqref{eq:shared_budget_equality}.

    \subsection{Index Assignment for Multi-Cell Storage} \label{subsec:bsa_apply}

    \begin{algorithm}[t]
    \algtext*{EndIf}
    \algtext*{EndWhile}
    \caption{BSA-Based Index Assignment Update}
    \label{alg:bsa}
    \begin{algorithmic}[1]
    \State \textbf{Input:} Fixed
    $(\boldsymbol{\Delta},\mathbf{u},\mathbf{v})$
    and initial index assignment $\pi(\cdot)$
    \State \textbf{Output:} Updated index assignment $\pi(\cdot)$
    
    \State Compute $C_\pi(v_i)$ for all $i=1,\dots,M$
    \State Order the indices as $\rho(1),\dots,\rho(M)$ such that
    \Statex \hspace{\algorithmicindent}
    $C_\pi(v_{\rho(1)})\geq\cdots\geq C_\pi(v_{\rho(M)})$
    \State Set $\ell\gets1$
    
    \While{$\ell\leq M$}
        \State Choose
        $j^\star\in
        \operatorname*{arg\,min}_{j\neq\rho(\ell)}
        \delta_\pi\bigl(\rho(\ell),j\bigr)$
    
        \If{$\delta_\pi\bigl(\rho(\ell),j^\star\bigr)<0$}
            \State
            $\pi(\cdot)
            \gets
            \pi^{(\rho(\ell)\leftrightarrow j^\star)}(\cdot)$
            \State Recompute $C_\pi(v_i)$ for all $i=1,\dots,M$
            \State Reorder $\rho(1),\dots,\rho(M)$ by non-ascending $C_\pi(v_i)$
            \State Set $\ell\gets1$
            \Comment{Restart from the highest-cost value}
        \Else
            \State Set $\ell\gets\ell+1$
        \EndIf
    \EndWhile
    
    \State \Return $\pi(\cdot)$
    \end{algorithmic}
    \end{algorithm}

    We next optimize the index assignment $\pi(\cdot)$ for fixed write/read margins $\boldsymbol{\Delta}$ and quantizer parameters $(\mathbf{u},\mathbf{v})$.
    Since the first term in~\eqref{eq:MSE_decomp} is independent of $\pi(\cdot)$, minimizing the reconstruction MSE over the index assignment is equivalent to minimizing $J(\pi;\boldsymbol{\Delta},\mathbf{u},\mathbf{v})$ over all bijective index assignments.
    
    To apply the BSA reviewed in Section~\ref{subsec:bsa}, we express $J$ as a sum of per-value distortion contributions.
    For fixed $(\boldsymbol{\Delta},\mathbf{u},\mathbf{v})$, define
    \begin{align}
    C_\pi(v_i)
    \triangleq
    p_Y(v_i)
    \sum_{j=1}^{M}
    P_{\pi(v_j)\mid\pi(v_i)}
    \left(
    \tilde{x}_i-v_j
    \right)^2,
    \label{eq:cost_BSA}
    \end{align}
    where the dependence of $C_\pi(v_i)$ on $(\boldsymbol{\Delta},\mathbf{u},\mathbf{v})$ is suppressed for notational simplicity.
    From \eqref{eq:J_def}, we obtain
    \begin{align}
    J(\pi;\boldsymbol{\Delta},\mathbf{u},\mathbf{v})
    =
    \sum_{i=1}^{M} C_\pi(v_i).
    \label{eq:J_BSA_decomp}
    \end{align}
    Thus, $C_\pi(v_i)$ quantifies the contribution of reconstruction value $v_i$ to the assignment-dependent objective under the current quantizer, write/read margins, and index assignment.
    
    For distinct indices $a$ and $b$, let $\pi^{(a\leftrightarrow b)}(\cdot)$ denote the assignment obtained by exchanging $\pi(v_a)$ and $\pi(v_b)$ while leaving all other assignments unchanged.
    Define the corresponding change in the objective as
    \begin{align}
    \delta_\pi(a,b)
    \triangleq
    J\!\left(
    \pi^{(a\leftrightarrow b)};
    \boldsymbol{\Delta},\mathbf{u},\mathbf{v}
    \right)-
    J\!\left(
    \pi;
    \boldsymbol{\Delta},\mathbf{u},\mathbf{v}
    \right).
    \label{eq:BSA_swap_cost}
    \end{align}
    A negative value of $\delta_\pi(a,b)$ indicates that exchanging the joint cell states assigned to $v_a$ and $v_b$ reduces the reconstruction MSE.
    
    The resulting BSA-based update is summarized in Algorithm~\ref{alg:bsa}.
    At the beginning of each search pass, the reconstruction values are ordered in non-ascending order of their current per-value costs.
    For the reconstruction value indexed by $\rho(\ell)$, the algorithm evaluates all possible swap partners and identifies the swap that yields the largest reduction in $J$.
    If this swap strictly decreases $J$, it is accepted, the per-value costs and their ordering are recomputed, and the search restarts from the reconstruction value with the largest updated cost.
    Otherwise, the algorithm proceeds to the next reconstruction value in the current ordering.

    During the BSA update, the write/read margins $\boldsymbol{\Delta}$ and quantizer parameters $(\mathbf{u},\mathbf{v})$ are fixed, and hence the physical transition matrix $P_{\hat{\mathbf{s}}\mid\mathbf{s}}$ remains unchanged.
    Nevertheless, a swap in $\pi(\cdot)$ changes which entries of this fixed     matrix correspond to each ordered pair of reconstruction values.
    Consequently, it changes $P_{\pi(v_j)\mid\pi(v_i)}$ in~\eqref{eq:cost_BSA} and may affect all per-value costs.
    
    The procedure terminates when a complete pass over the ordered reconstruction values produces no improving swap.
    Each accepted swap strictly decreases $J(\pi;\boldsymbol{\Delta},\mathbf{u},\mathbf{v})$.
    Since the first term in~\eqref{eq:MSE_decomp} is independent of $\pi(\cdot)$, the same swap also decreases the reconstruction MSE for fixed $(\boldsymbol{\Delta},\mathbf{u},\mathbf{v})$.
    Because the assignment space is finite, the algorithm reaches a pairwise local optimum after a finite sequence of improving swaps.

    \subsection{Overall Alternating Algorithm} \label{subsec:alternating_opt}

    \begin{algorithm}[t]
    \algtext*{EndIf}
    \caption{Proposed Alternating Optimization}
    \label{alg:joint_opt}
    \begin{algorithmic}[1]
    \State \textbf{Input:} Source distribution $f_X$, number of cells $K$,
    number of states per cell $L$, voltage-window width $W$, and tolerance
    $\varepsilon$
    \State \textbf{Output:} $\pi(\cdot)$, $\mathbf{u}$, $\mathbf{v}$, and
    $\boldsymbol{\Delta}$
    
    \State Set $M\gets L^K$
    \State Initialize $(\mathbf{u},\mathbf{v})$ using the non-uniform (Lloyd--Max) or uniform quantizer designed for a noiseless channel
    \State Order the joint states as
    $\mathbf{s}_1,\dots,\mathbf{s}_M$ lexicographically
    \State Set $\pi(v_i)\gets\mathbf{s}_i$ for $i=1,\dots,M$
    \State Set
    $\boldsymbol{\Delta}^{(k)}
    \gets
    \dfrac{W}{2(L-1)}\mathbf{1}_{2(L-1)}$
    for $k=1,\dots,K$
    \State Compute
    $\operatorname{MSE}^{(0)}
    \gets
    \operatorname{MSE}
    (\pi,\mathbf{u},\mathbf{v},\boldsymbol{\Delta})$
    \State Set $\ell\gets0$
    
    \Repeat
        \State Set $\ell\gets\ell+1$
    
        \State Update $\pi(\cdot)$ using Algorithm~\ref{alg:bsa} for fixed
        $(\boldsymbol{\Delta},\mathbf{u},\mathbf{v})$
    
        \State Update $(\widetilde{\mathbf{u}},\widetilde{\mathbf{v}})$ using the selected CAQ for fixed $(\boldsymbol{\Delta},\pi)$

        \If{$\operatorname{MSE}(\pi, \widetilde{\mathbf{u}},\widetilde{\mathbf{v}},\boldsymbol{\Delta})
        \leq \operatorname{MSE}(\pi,\mathbf{u},\mathbf{v},\boldsymbol{\Delta})
        $}        
        \State $(\mathbf{u},\mathbf{v}) \gets (\widetilde{\mathbf{u}}, \widetilde{\mathbf{v}})$
        \EndIf
    
        \State Obtain $\widetilde{\boldsymbol{\Delta}}$ using
        Theorem~\ref{thm:write_read_margins_opt} or Theorem~\ref{thm:shared_water_filling} 
    
        \If{$\operatorname{MSE}
        (\pi,\mathbf{u},\mathbf{v},\widetilde{\boldsymbol{\Delta}}) \leq \operatorname{MSE}
        (\pi,\mathbf{u},\mathbf{v},\boldsymbol{\Delta})$}
            \State
            $\boldsymbol{\Delta}
            \gets
            \widetilde{\boldsymbol{\Delta}}$    
        \EndIf
    
        \State
        $\operatorname{MSE}^{(\ell)}
        \gets
        \operatorname{MSE}
        (\pi,\mathbf{u},\mathbf{v},\boldsymbol{\Delta})$
    
    \Until{$\left|\operatorname{MSE}^{(\ell)} - \operatorname{MSE}^{(\ell-1)}\right| \leq\varepsilon$}
    
    \State \Return $\pi(\cdot)$, $\mathbf{u}$, $\mathbf{v}$, and
    $\boldsymbol{\Delta}$
    \end{algorithmic}
    \end{algorithm}

    We integrate the index assignment, quantizer, and write/read margin updates into the alternating optimization procedure summarized in Algorithm~\ref{alg:joint_opt}. 
    At each outer iteration, the index assignment, quantizer, and write/read margins are updated sequentially, with the remaining components held fixed.
    The index assignment is updated using Algorithm~\ref{alg:bsa}, and the quantizer is updated using the selected CAQ variant.
    The write/read margins are then updated using Theorem~\ref{thm:write_read_margins_opt} for the cell-specific design or Theorem~\ref{thm:shared_water_filling} for the common margin design.

    For initialization, the quantizer is optimized for a noiseless channel, and the write/read margins are uniformly allocated over the $2(L-1)$ directed adjacent-state transitions of each cell. 
    The index assignment is initialized lexicographically as
    $\pi^{(0)}(v_i)=(s_1,\dots,s_K)$, where $i = 1+\sum_{k=1}^{K}(s_k-1)L^{K-k}$ for $s_k\in[L]$.
    This lexicographic assignment serves only as a simple deterministic starting point and is subsequently optimized by BSA.
    
    Because the write/read margin update minimizes the surrogate objective $\widetilde{J}$ rather than the exact MSE, its candidate is accepted only when it reduces the exact MSE.
    We apply the same acceptance rule to the quantizer update, while BSA inherently accepts only MSE-reducing swaps.
    Consequently, the exact MSE sequence is monotonically non-increasing and, being bounded below by zero, converges to a finite limit.
    The procedure terminates when the change between two consecutive outer iterations does not exceed a prescribed real value $\varepsilon>0$.
    
\begin{figure}[!t]
    \centering
    \includegraphics[width=0.40\textwidth]{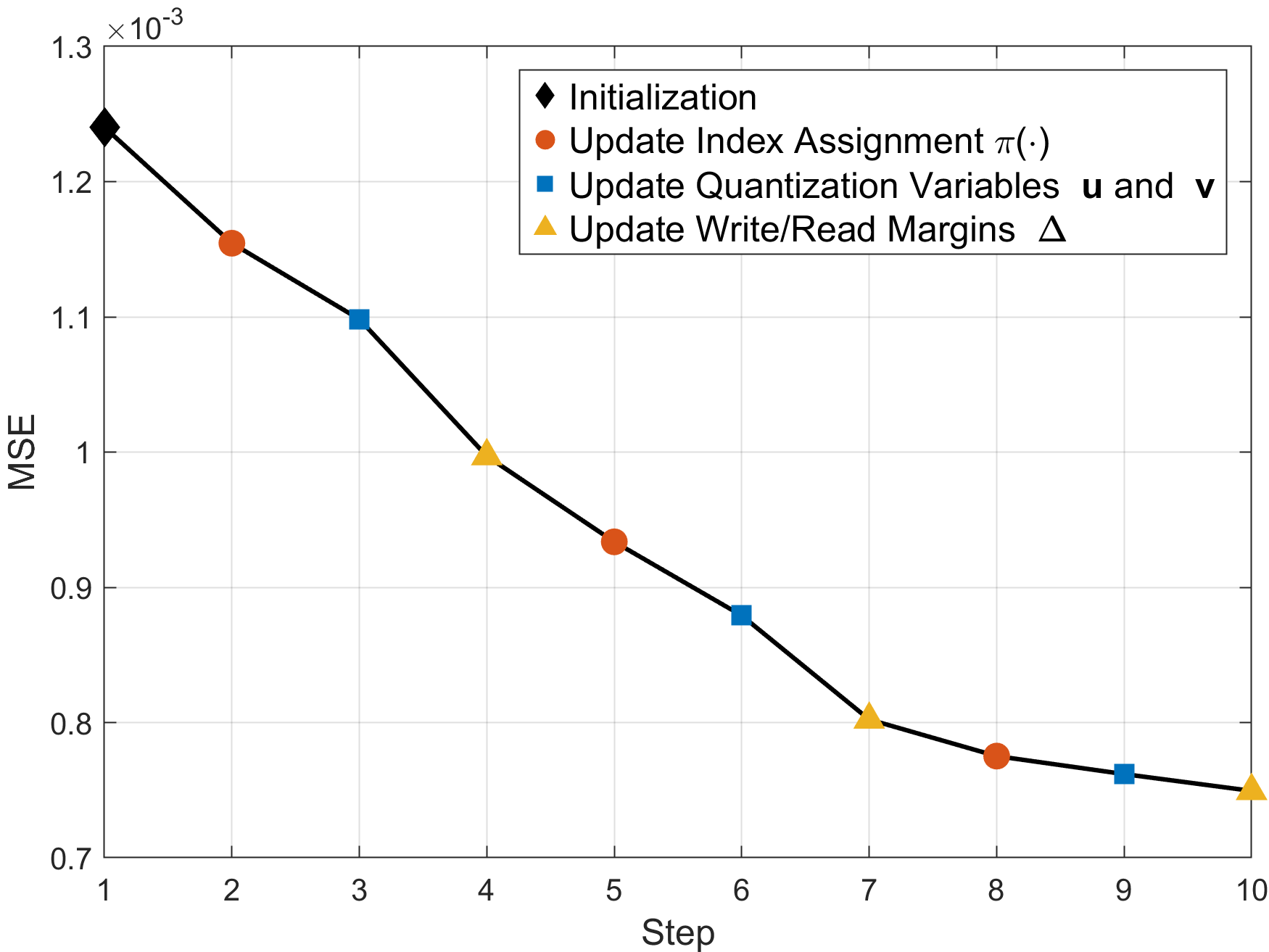}
    \caption{Convergence behavior of the proposed algorithm for $L=4$, $K=3$, $1/\sigma^2=17$~dB, and non-uniform CAQ.}
    \label{fig:convergence}
    \vspace{-4mm}
    \end{figure}

    Fig.~\ref{fig:convergence} illustrates a representative convergence trajectory.
    The MSE decreases as the index assignment, quantizer, and write/read margins are updated in succession.

\section{Numerical Results}\label{sec:results}

    We conduct three sets of experiments: (i) data retrieval on a Gaussian source, which verifies the reconstruction quality of continuous-valued data, (ii) an ablation study isolating the contribution of index assignment, CAQ, and write/read margin optimization ($\boldsymbol{\Delta}$), and (iii) downstream inference on pretrained ResNet-18~\cite{He2016deep} and Llama 3.2-1B~\cite{Grattafiori2024llama} models, which assesses the impact of flash-channel distortion when the proposed framework is applied to their stored weights.
    Throughout, we consider 2-bit-per-cell flash ($L=4$), set $W=3$, and let $\sigma_i^{(k)}=\sigma$ for all $i$ and $k$, so that the channel quality is fully characterized by $\sigma$.

    We compare the proposed method against a baseline that combines the natural lexicographic index assignment with BER-optimized write/read margins, denoted \emph{Natural\,+\,BER-optimized}, which proceeds in four separate stages:
    \begin{enumerate}
        \item Quantize the source data by the non-uniform (Lloyd--Max) or uniform quantizer designed for a noiseless channel.
        \item Assign the quantization indices to cell states by the lexicographic ordering described in Section~\ref{subsec:alternating_opt}.
        \item Optimize the write/read margins to minimize the overall BER as in~\cite{Kim2012Verify}, using the state probabilities induced by Step~1.
        \item Refine the quantizer by CAQ under the channel obtained in Step~3.
    \end{enumerate}
    This pipeline optimizes the margins for BER rather than MSE, fixes the index assignment, and does not iterate the three components jointly.
    For the Gaussian data retrieval, we additionally consider \emph{Natural\,+\,Uniform\,$\boldsymbol{\Delta}$}, which follows the same pipeline but replaces Step~3 with a uniform allocation of the voltage window over the $2(L-1)$ directed adjacent-state transitions of each cell.
    For the pretrained-model experiments we also include an \emph{FP-direct storage} baseline (denoted \emph{FP8\,+\,BER-optimized}), in which the parameters are rounded to the per-tensor scaled FP8 (E4M3) format, stored in conventional Gray-coded MLC cells ($11,10,00,01$), and read through a channel whose margins are BER-optimized as in~\cite{Kim2012Verify}.
    Values corrupted into NaN are replaced by zero before inference to prevent propagation through subsequent computations.

    \subsection{Data Retrieval}\label{subsec:data_retrieval}
    \begin{figure}[!t]
    \centering
    \subfloat[]{
        \includegraphics[width=0.38\textwidth]{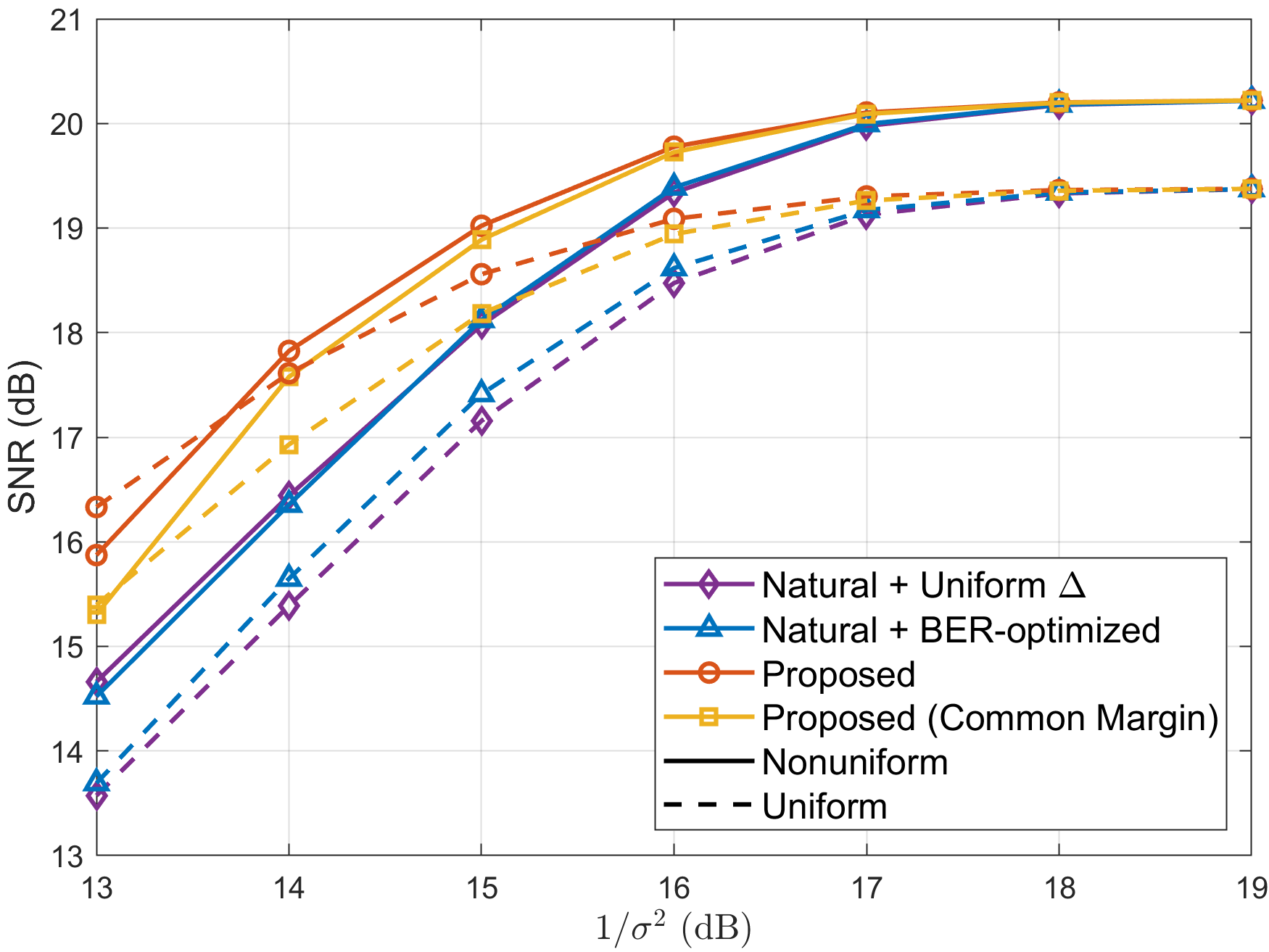}
        \label{fig:retrieval_L4K2}
    }
    \hfill
    \subfloat[]{
        \includegraphics[width=0.38\textwidth]{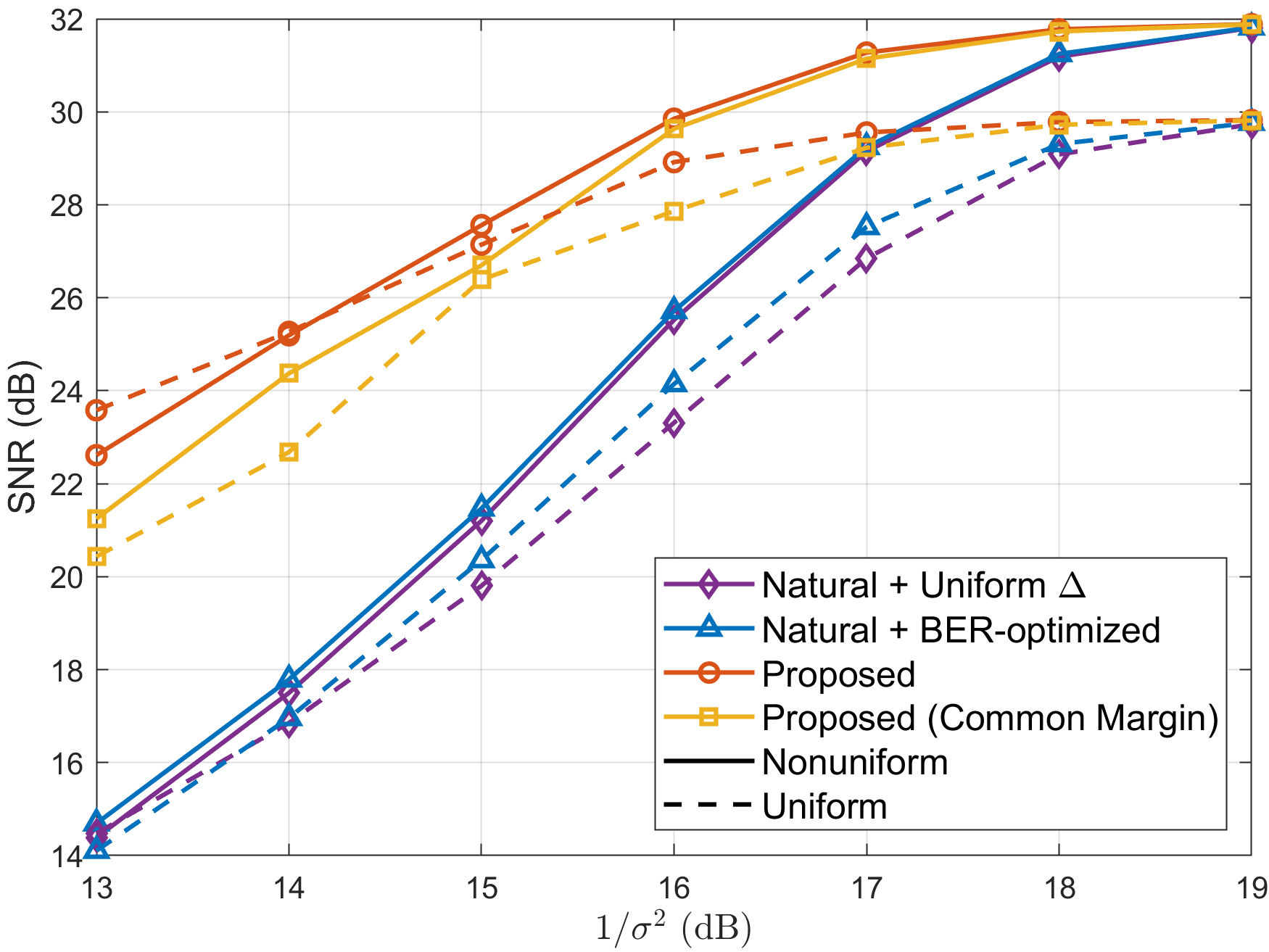}
        \label{fig:retrieval_L4K3}
    }
    \caption{Reconstruction SNR for the Gaussian source $X \sim \mathcal{N}(0, 1)$: (a) 16-level quantization and (b) 64-level quantization. Solid and dashed lines denote non-uniform and uniform quantization, respectively. \emph{Proposed} and \emph{Proposed (Common Margin)} denote Algorithm~\ref{alg:joint_opt} with the write/read margins updated by Theorem~\ref{thm:write_read_margins_opt} and Theorem~\ref{thm:shared_water_filling}, respectively. \emph{Natural\,+\,BER-optimized} and \emph{Natural\,+\,Uniform\,$\boldsymbol{\Delta}$} use the natural lexicographic index assignment with BER-optimized~\cite{Kim2012Verify} and uniformly allocated margins, respectively.}
    \label{fig:retrieval}
    \vspace{-2mm}
    \end{figure}
    We assume a Gaussian source, $X \sim \mathcal{N}(0,1)$, and consider 16-level and 64-level quantizers, corresponding to two and three MLC cells, respectively.
    The reconstruction quality is reported in terms of SNR (dB), defined as $10\log_{10}\!\left(\mathrm{VAR}(X)/\mathbb{E}[(X-\widehat{X})^2]\right)$.

    Fig.~\ref{fig:retrieval}(a) compares the reconstruction SNR under 16-level quantization.
    For both quantizer types, the proposed method achieves the highest SNR, followed by the common margin variant and the two natural-assignment baselines, showing that optimizing the margins independently across cells is beneficial.
    Even so, the common margin variant retains a substantial portion of the gain while reducing calibration and implementation overhead.
    The two baselines perform comparably, indicating that BER-optimized margins provide only a modest gain over uniform margins.
    The gap to \emph{Natural\,+\,BER-optimized} widens as the channel degrades, confirming that BER-oriented optimization becomes increasingly insufficient when storage errors cause non-uniform value distortion, whereas the proposed design allocates the margins according to the distortion impact of each error event.
    The same ordering holds under 64-level quantization in Fig.~\ref{fig:retrieval}(b), where the gain becomes more pronounced: a higher resolution involves a larger joint state space, making the index assignment and the multi-cell margins more important.

    Tables~\ref{tab:delta_example} and~\ref{tab:ia_example} show the optimized $\boldsymbol{\Delta}$ and a slice of the optimized $\pi(\cdot)$ for $L=4$, $K=3$, and $1/\sigma^2=14$~dB under non-uniform quantization.
    In what follows, the \emph{reconstruction index gap} denotes $|j-j'|$, the difference between the indices of the reconstruction values assigned to two adjacent states.
    Since no assignment can keep this gap small across all adjacent transitions, some transitions must carry large gaps, and the framework protects precisely those transitions with larger margins.
    The middle transition $s_k=2\leftrightarrow s_k=3$ receives the largest margin in every cell and thus acts as a protected boundary across which a large index gap can be placed.
    Along the $s_2$ direction, for instance, the transition $s_2=3\leftrightarrow s_2=4$ connects indices with gap $1$ in every column of Table~\ref{tab:ia_example}, whereas $s_2=1\leftrightarrow s_2=2$ consistently connects indices with gap $4$, and the same pattern holds for the other values of $s_3$; correspondingly, the former margin for $k=2$ in Table~\ref{tab:delta_example} is roughly half the latter.
    The assignment is therefore not determined in isolation but rearranged jointly with the margins, yielding a pseudo-Gray assignment adapted to the flash channel.

    \begin{table}[!t]
    \centering
    \caption{Optimized Write/Read Margins for $L=4$, $K=3$, $1/\sigma^2=14$~dB, and Non-Uniform Quantization}
    \label{tab:delta_example}
    \footnotesize
    \renewcommand{\arraystretch}{1.0}
    \begin{tabular*}{\columnwidth}{@{\extracolsep{\fill}}c|cccccc}
    \toprule
    $k$ & $\Delta^{(k)}_{1,2}$ & $\Delta^{(k)}_{2,1}$ & $\Delta^{(k)}_{2,3}$ & $\Delta^{(k)}_{3,2}$ & $\Delta^{(k)}_{3,4}$ & $\Delta^{(k)}_{4,3}$ \\
    \midrule
    1 & 0.3854 & 0.3461 & 0.7450 & 0.7524 & 0.3628 & 0.4082 \\
    2 & 0.5607 & 0.5494 & 0.7021 & 0.6279 & 0.2761 & 0.2838 \\
    3 & 0.4502 & 0.5145 & 0.6084 & 0.6263 & 0.3843 & 0.4163 \\
    \bottomrule
    \end{tabular*}
    \end{table}

    \begin{table}[!t]
    \centering
    \caption{Example of Index Assignment for $L=4$, $K=3$, $1/\sigma^2=14$~dB, and Non-Uniform Quantization, Shown for $s_3=1$}
    \label{tab:ia_example}
    \footnotesize
    \renewcommand{\arraystretch}{1.0}
    \begin{tabular*}{\columnwidth}{@{\extracolsep{\fill}}c|cccc}
    \toprule
    $s_2 \backslash s_1$ & 1 & 2 & 3 & 4 \\
    \midrule
    1 & $v_{52}$ & $v_{51}$ & $v_{22}$ & $v_{21}$ \\
    2 & $v_{56}$ & $v_{55}$ & $v_{18}$ & $v_{17}$ \\
    3 & $v_{61}$ & $v_{63}$ & $v_{2}$  & $v_{4}$  \\
    4 & $v_{62}$ & $v_{64}$ & $v_{1}$  & $v_{3}$  \\
    \bottomrule
    \end{tabular*}
    \end{table}

    \subsection{Ablation Study} \label{subsec:ablation}

    \begin{table*}[!t]
    \centering
    \caption{Ablation Study of the Proposed Framework: Reconstruction SNR (dB) for $L=4$, $K=3$, and Non-Uniform Quantization Across Noise Levels $1/\sigma^2$}
    \label{tab:ablation}
    \footnotesize
    \renewcommand{\arraystretch}{1.0}
    \begin{tabular*}{\textwidth}{@{\extracolsep{\fill}}c|cccccccc}
    \toprule
    $1/\sigma^2$ (dB)
    & Init.
    & IA only
    & CAQ only
    & $\boldsymbol{\Delta}$ only
    & IA\,+\,CAQ
    & IA\,+\,$\boldsymbol{\Delta}$
    & CAQ\,+\,$\boldsymbol{\Delta}$
    & Proposed \\
    \midrule
    13 & 14.387 & 15.094 & 14.387 & 14.941 & 15.094 & 21.752 & 14.941 & \textbf{22.752} \\
    14 & 17.500 & 18.192 & 17.500 & 18.027 & 18.192 & 24.395 & 18.027 & \textbf{25.289} \\
    15 & 21.203 & 21.847 & 21.203 & 21.689 & 21.847 & 27.197 & 21.785 & \textbf{27.792} \\
    16 & 25.334 & 25.878 & 25.524 & 25.732 & 25.878 & 29.616 & 25.861 & \textbf{29.944} \\
    17 & 29.065 & 29.375 & 29.151 & 29.292 & 29.610 & 31.071 & 29.305 & \textbf{31.129} \\
    18 & 31.083 & 31.169 & 31.186 & 31.146 & 31.340 & 31.563 & 31.270 & \textbf{31.781} \\
    \bottomrule
    \end{tabular*}
    \end{table*}

    Table~\ref{tab:ablation} presents an ablation study for $L=4$ and $K=3$ with non-uniform quantization, with all entries reported as reconstruction SNR in dB.
     We compare the proposed framework against partial schemes that update only selected components among the index assignment, CAQ, and the write/read margins, denoted in this subsection by IA, CAQ, and $\boldsymbol{\Delta}$, respectively.
    The ``Init.'' column corresponds to the initialization of Algorithm~\ref{alg:joint_opt}, before any optimization step is applied.
    For each partial scheme, we run the alternating procedure of Algorithm~\ref{alg:joint_opt} but activate only the update steps corresponding to the selected components, holding the remaining ones at their initialized values.

    Updating any single component in isolation provides only limited improvement: at $1/\sigma^2=13$~dB, IA alone and $\boldsymbol{\Delta}$ alone raise the SNR from $14.387$~dB to $15.094$~dB and $14.941$~dB, respectively.
    In contrast, IA$+\boldsymbol{\Delta}$ reaches $21.752$~dB at the same noise level, an improvement of more than $6.6$~dB over either component alone.
    The main performance gain therefore comes from aligning the index assignment with the optimized margins, consistent with the interpretation of Tables~\ref{tab:delta_example} and~\ref{tab:ia_example}.

    Adding CAQ on top of IA$+\boldsymbol{\Delta}$ improves the SNR further, from $21.752$~dB to $22.752$~dB at $1/\sigma^2=13$~dB and from $24.395$~dB to $25.289$~dB at $14$~dB.
    In some entries, however, adding CAQ leaves the SNR unchanged.
    The threshold update in \eqref{eq:non_uniform_threshold} is obtained from an unconstrained stationarity condition and therefore does not necessarily preserve the ordering of the quantization thresholds~\cite{Farvardin1987optimal}. Accordingly, a candidate update is rejected if it violates the quantizer feasibility conditions or increases the MSE, in which case the current quantizer is retained.

    Overall, the proposed framework achieves the highest SNR across all channel conditions, confirming that the three components play complementary roles within the joint alternating procedure.

    \subsection{ResNet-18}
    \label{subsec:resnet}

    \begin{figure}[!t] 
    \centering
    \subfloat[]{
        \includegraphics[width=0.38\textwidth]{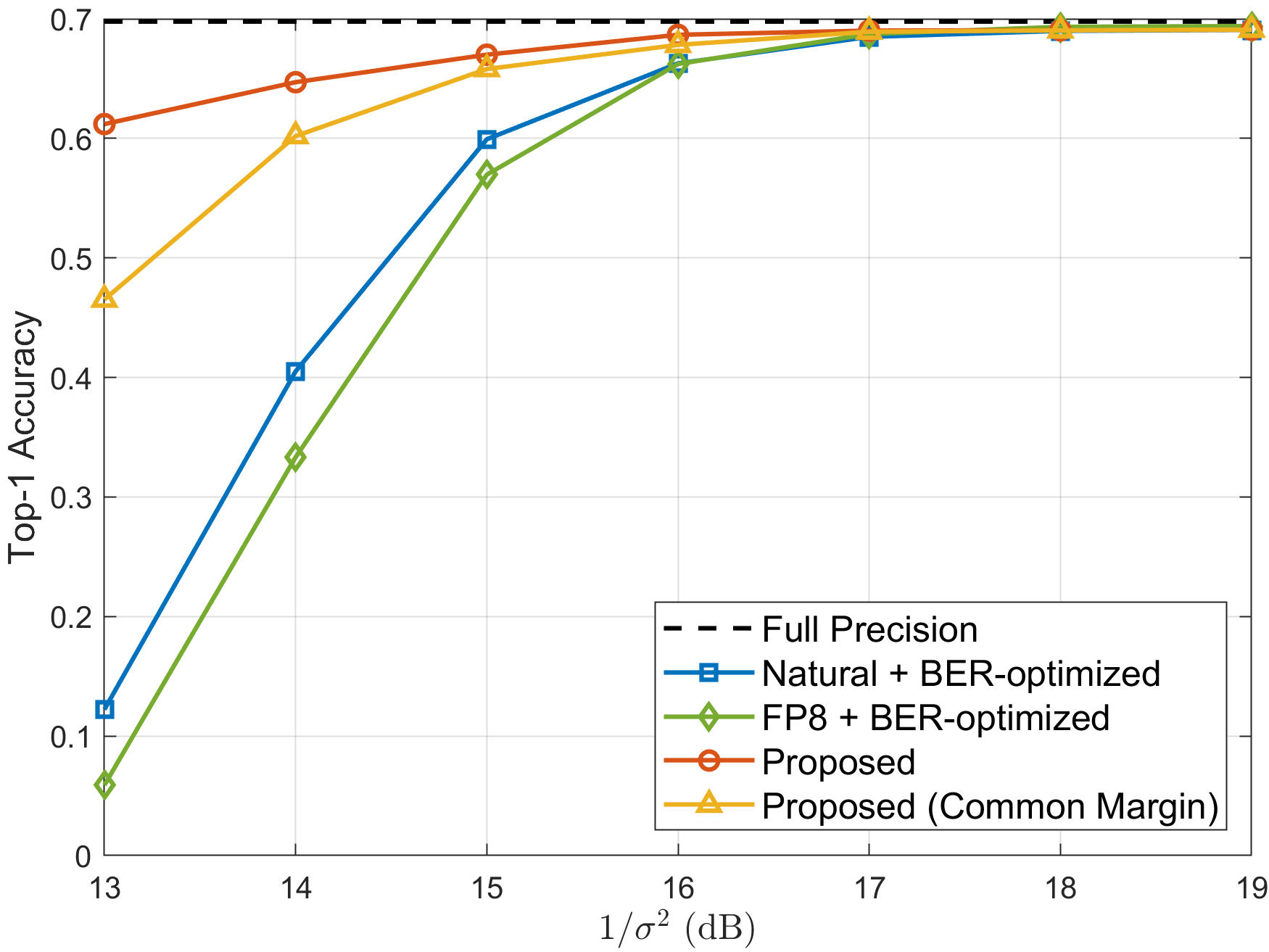}
        \label{fig:ResNet_Top1_L4K4_nonuniform}
    }
    \hfill
    \subfloat[]{
        \includegraphics[width=0.38\textwidth]{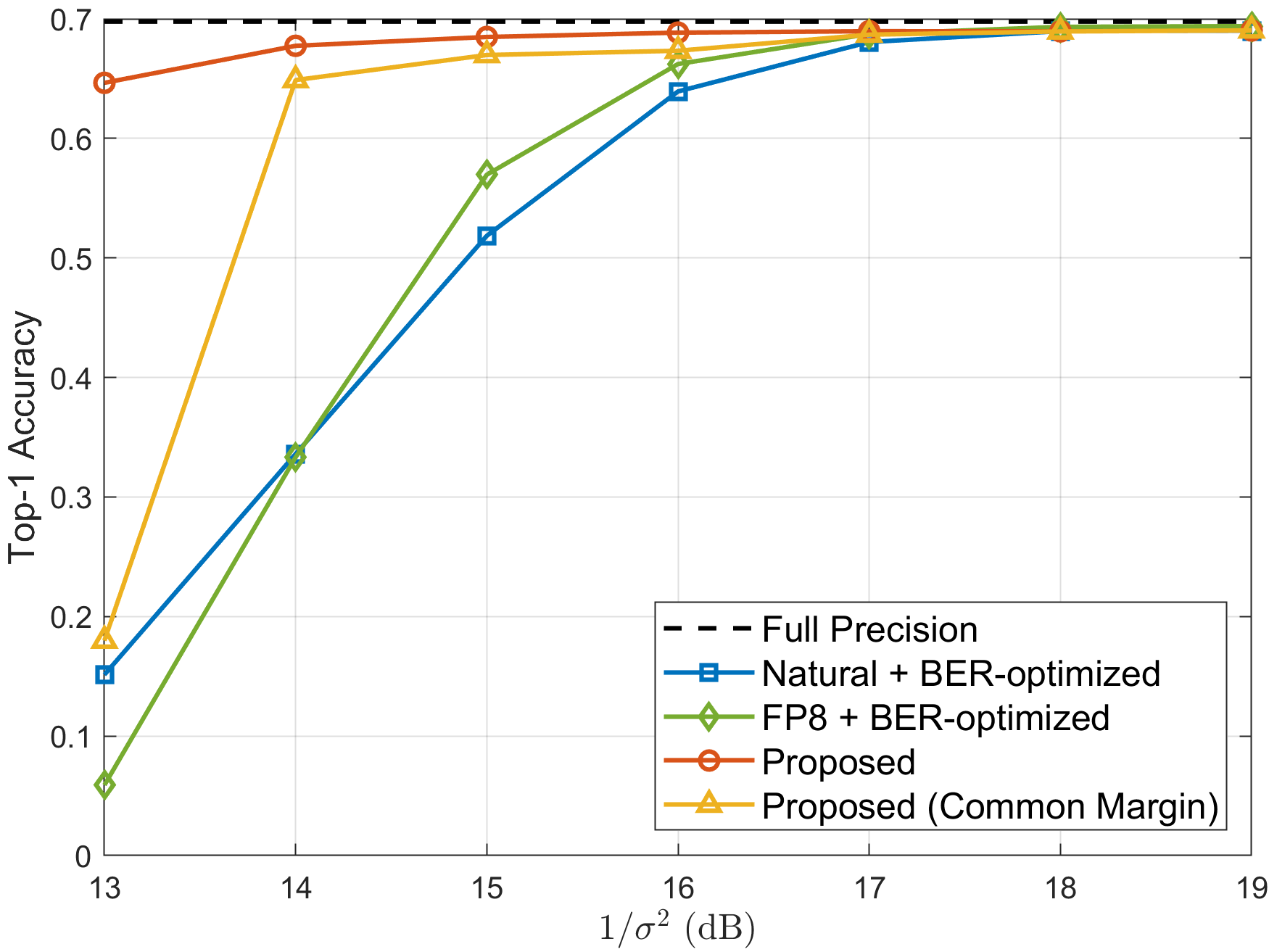}
        \label{fig:ResNet_Top1_L4K4_uniform}
    }
    \caption{Top-1 accuracy of ResNet-18 under 256-level quantization (four MLC cells): (a) non-uniform quantization, (b) uniform quantization. \emph{Full Precision} denotes the original pretrained model, and \emph{FP8\,+\,BER-optimized} stores the weights in per-tensor scaled FP8 (E4M3) format in Gray-coded MLC cells with BER-optimized margins~\cite{Kim2012Verify}; the other schemes are as in Fig.~\ref{fig:retrieval}.}
    \label{fig:ResNet_M256}
    \vspace{-2mm}
    \end{figure}

    We next evaluate the proposed framework on a downstream inference task using a pretrained ResNet-18 model and the ImageNet-1k validation set~\cite{Deng2009imagenet}.
    The weights here come from $T$ heterogeneous tensors with widely varying tensor-wise distributions $f_X^{(1)},\dots,f_X^{(T)}$.
    Pooling all weights into a single source distribution weighted by tensor size would let large tensors dominate the design objective and leave small but inference-critical tensors effectively ignored.
    
    We instead set the source density to the tensor-balanced mixture $f_X(x)=\frac{1}{T}\sum_{t=1}^{T} f_X^{(t)}(x)$.
    Since all tensors are stored under the same quantizer, index assignment, and margins, the reconstruction MSE then becomes $\frac{1}{T}\sum_{t=1}^{T}\mathrm{MSE}^{(t)}$, where $\mathrm{MSE}^{(t)}$ denotes the MSE for the source density $f_X^{(t)}$.
    The design objective is thus the unweighted average of the per-tensor MSEs, with each tensor contributing equally regardless of its size.
    The same construction is used for the Llama experiment in Section~\ref{subsec:llama}.

    We apply the framework to the weight tensors of the convolutional layers, the downsampling layers, and the final fully connected layer, and reload the reconstructed weights into the network for inference.
    We consider 256-level quantization (four MLC cells) and evaluate both quantizer types.
    Fig.~\ref{fig:ResNet_M256} shows the resulting Top-1 accuracies, where the full-precision model attains approximately $0.70$.
    Across both quantizer types, the proposed method preserves the accuracy substantially better than \emph{Natural\,+\,BER-optimized} and \emph{FP8\,+\,BER-optimized} as the channel degrades.

    \begin{figure}[!t]
    \centering
    \subfloat[]{
        \includegraphics[width=0.38\textwidth]{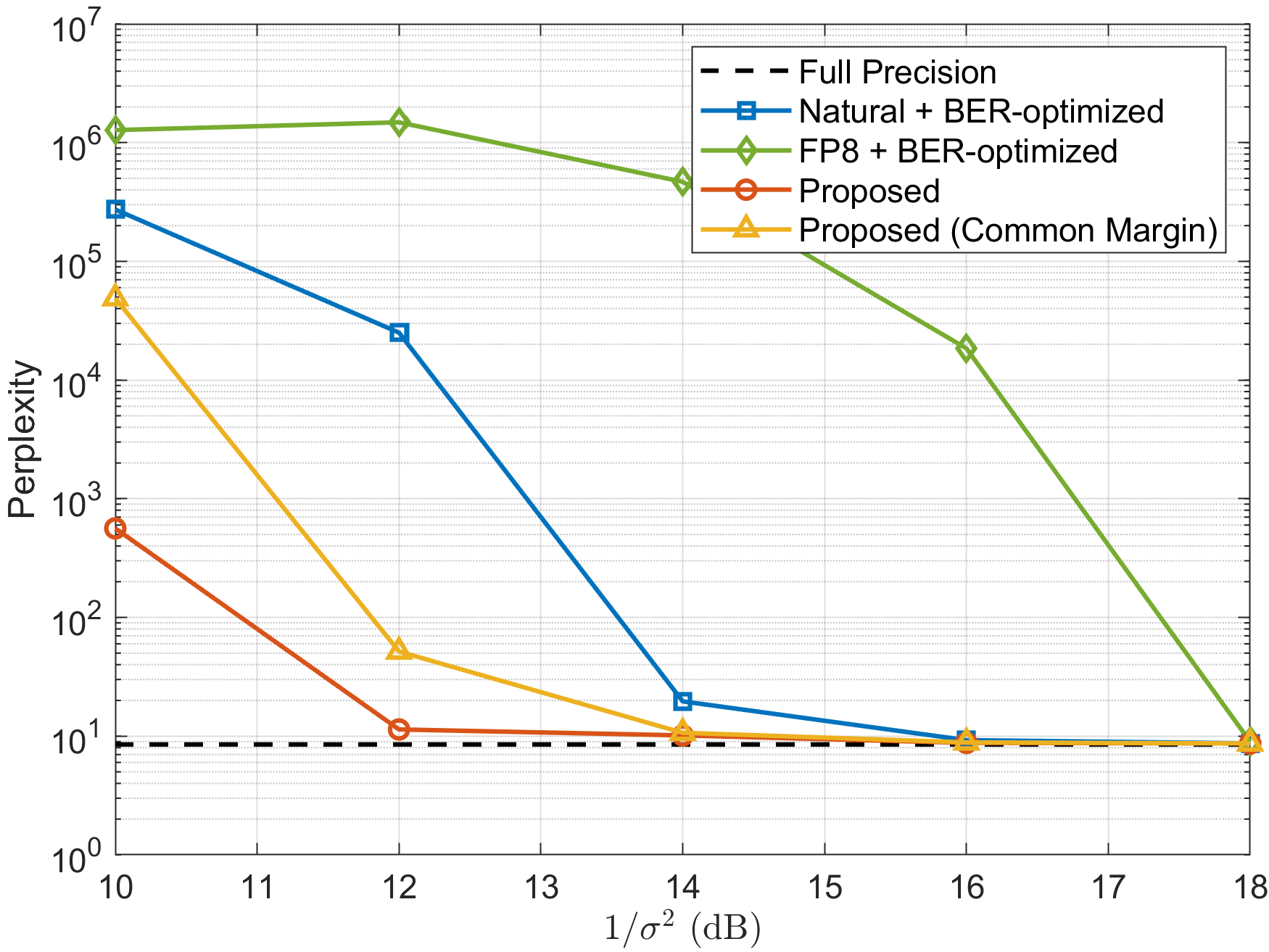}
        \label{fig:Llama_Perplexity_L4K4_nonuniform}
    }
    \hfill
    \subfloat[]{
        \includegraphics[width=0.38\textwidth]{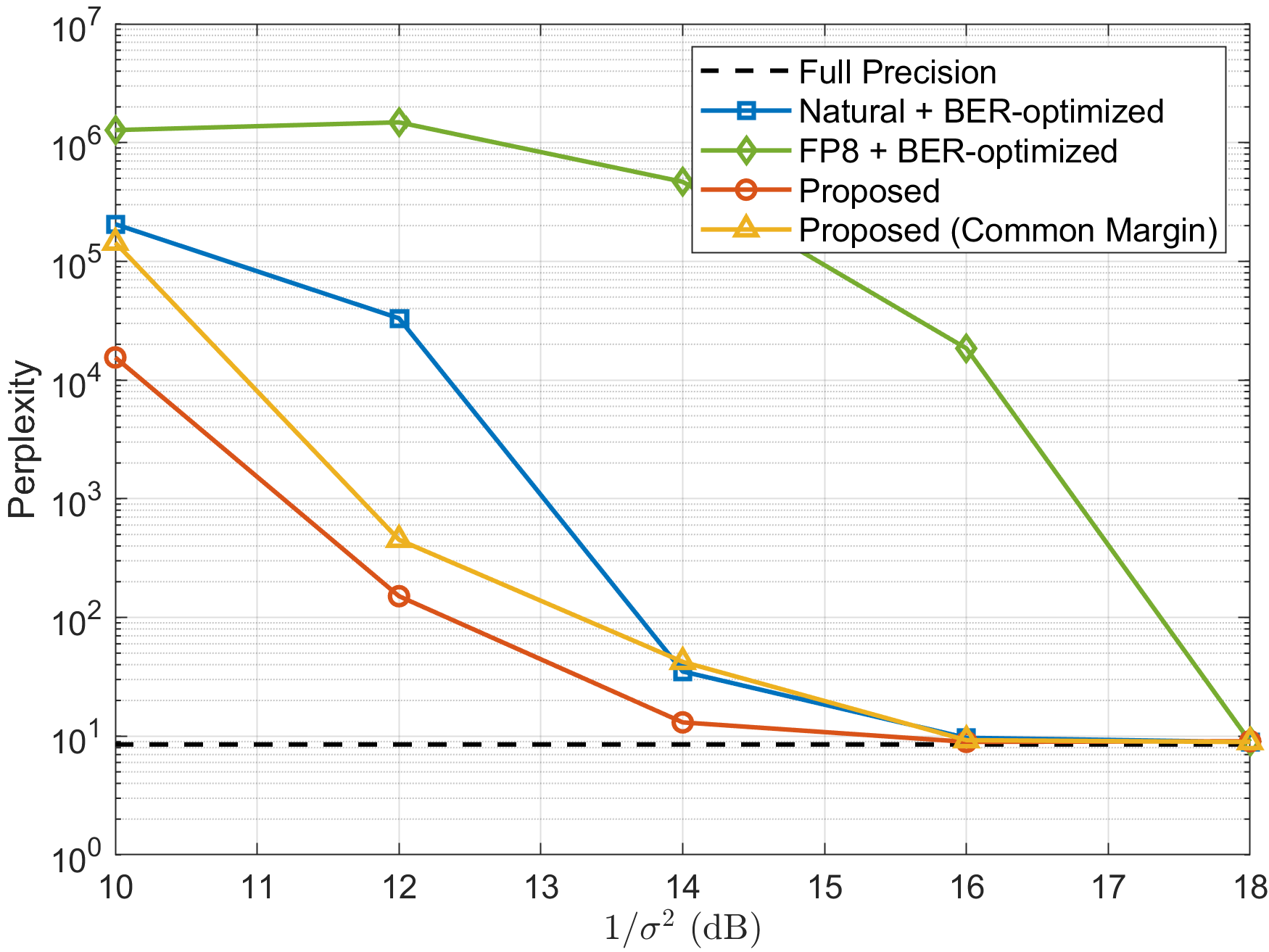} 
        \label{fig:Llama_Perplexity_L4K4_uniform}
    }
    \caption{Perplexity of Llama 3.2-1B under 256-level quantization (four MLC cells), evaluated on WikiText-2: (a) non-uniform quantization, (b) uniform quantization. The schemes are as in Fig.~\ref{fig:ResNet_M256}.}
    \label{fig:Llama_M256}
    \vspace{-2mm}
    \end{figure}
    
    \begin{figure}[!t]
    \centering
    \subfloat[]{
        \includegraphics[width=0.38\textwidth]{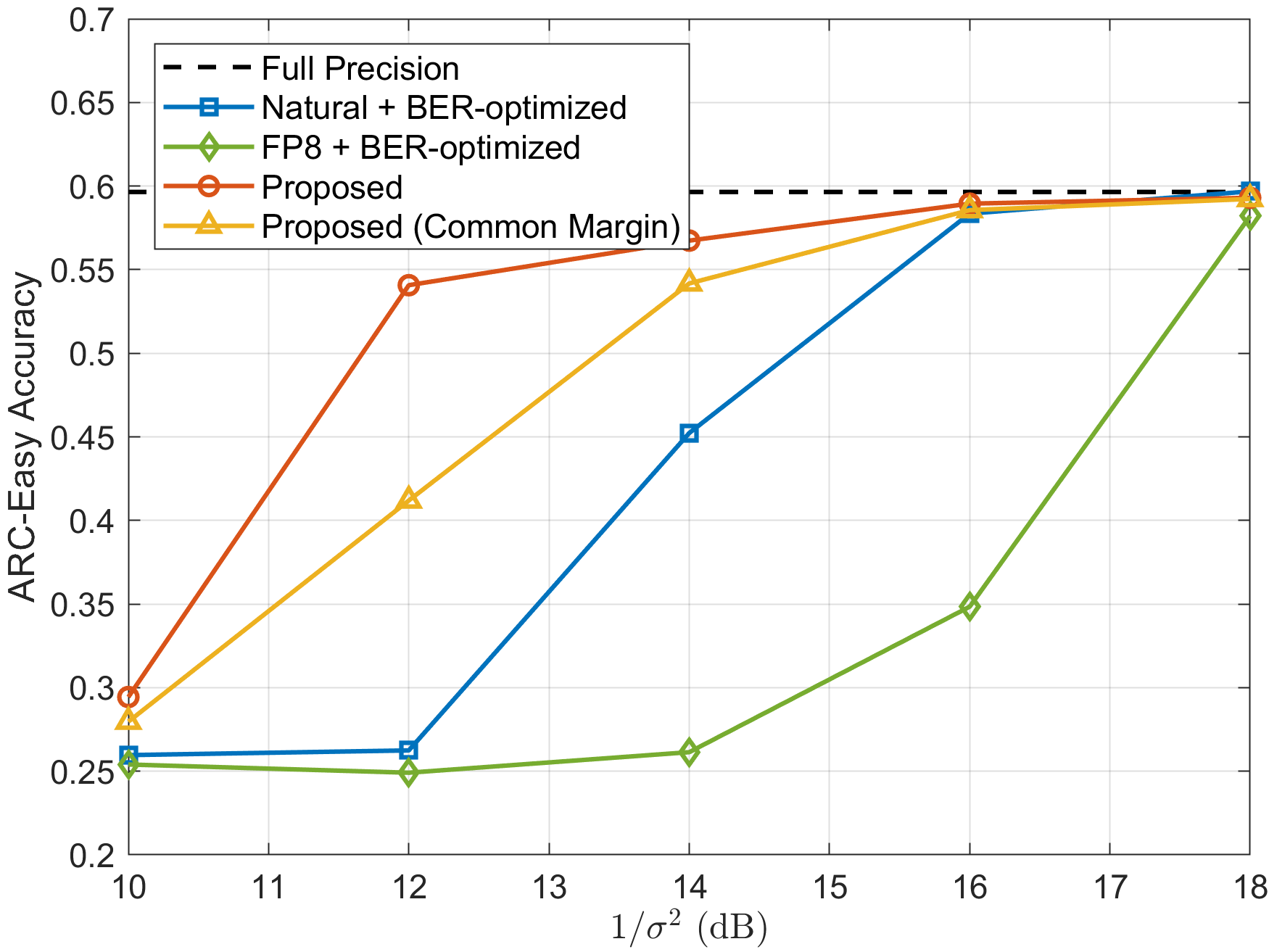}
        \label{fig:Llama_ARC_L4K4_nonuniform}
    }
    \hfill
    \subfloat[]{
        \includegraphics[width=0.38\textwidth]{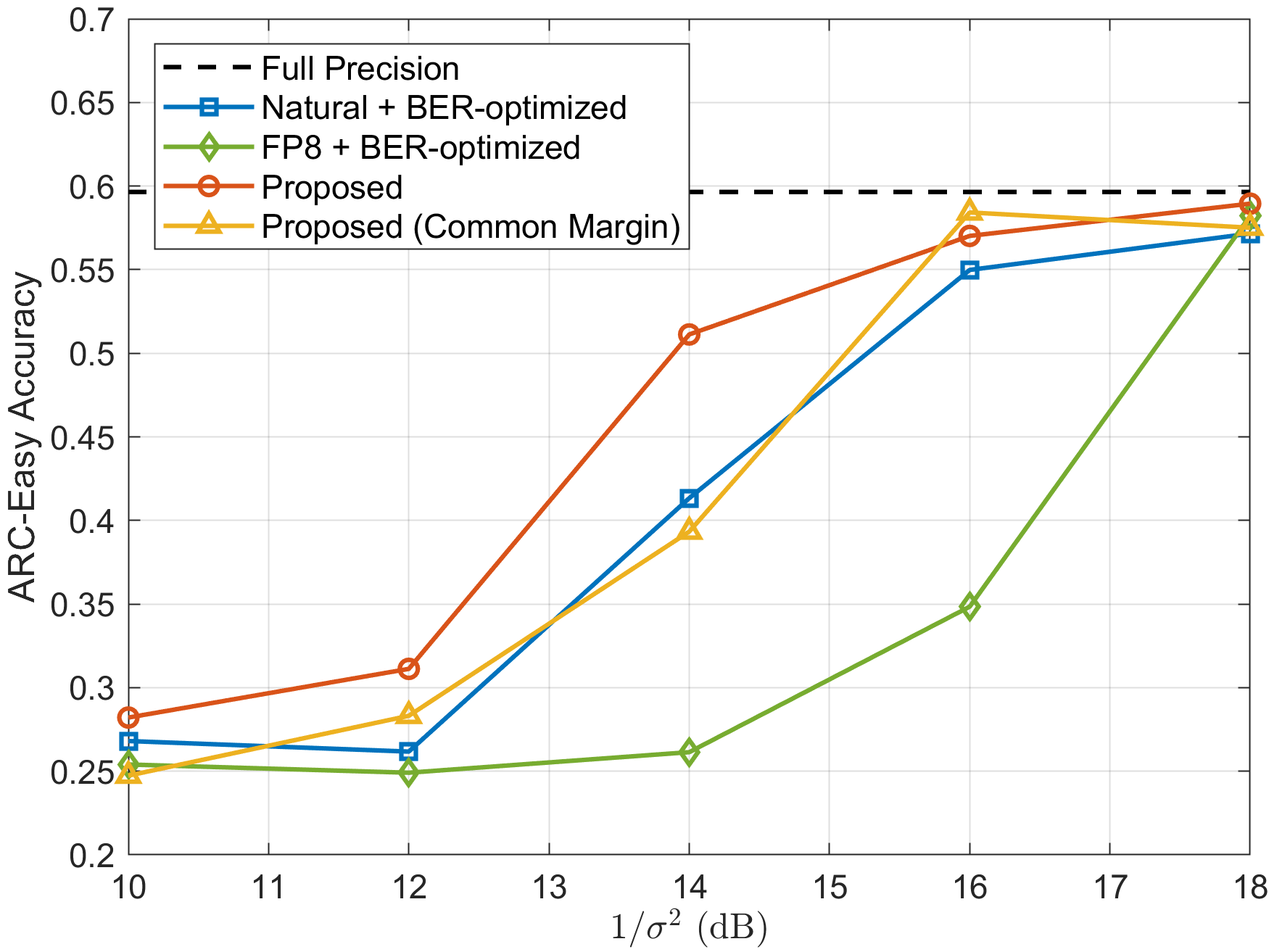} 
        \label{fig:Llama_ARC_L4K4_uniform}
    }
    \caption{ARC-Easy accuracy of Llama 3.2-1B under 256-level quantization (four MLC cells): (a) non-uniform quantization, (b) uniform quantization. The schemes are as in Fig.~\ref{fig:ResNet_M256}.}
    \label{fig:Llama_ARC_M256}
    \vspace{-2mm}
    \end{figure}

    As a reference point, consider $1/\sigma^2=15$~dB, a regime in which the raw BER is approximately $2\times10^{-3}$ under uniformly separated states and optimal hard decision.
    Under non-uniform quantization, \emph{Natural\,+\,BER-optimized} loses about $14\%$ of the full-precision accuracy, whereas the proposed method and its common margin variant lose about $4\%$ and $6\%$, respectively.
    Under uniform quantization the contrast is larger: the corresponding losses are about $26\%$, $2\%$, and $4\%$.
    
    \subsection{Llama 3.2-1B}
    \label{subsec:llama}

    We further evaluate the proposed framework using Llama 3.2-1B to examine its applicability to large language model inference.
    We focus on the projection matrices inside the transformer blocks, since they constitute the dominant repeated multiply--accumulate operations in LLM inference. 
    Hence, we suppose that the query, key, value, output, gate, up, and down projections are stored in flash memories.
    The tensor-balanced source distribution of Section~\ref{subsec:resnet} is used, with each projection matrix treated as a separate tensor.
    We consider 256-level quantization (four MLC cells) and evaluate both quantizer types.

    The reconstructed model is evaluated in two complementary ways: (i) perplexity on the WikiText-2 validation set~\cite{Merity2016pointer}, which probes weight-level distortion through the next-token likelihood, and (ii) accuracy on the ARC-Easy benchmark~\cite{Clark2018think}, a multiple-choice question-answering task that reflects retained downstream capability.
    The full-precision model attains a perplexity of $8.51$ and an ARC-Easy accuracy of approximately $0.59$, shown as dashed lines in Figs.~\ref{fig:Llama_M256} and~\ref{fig:Llama_ARC_M256}.

    Fig.~\ref{fig:Llama_M256} reports the perplexity under (a) non-uniform and (b) uniform quantization.
    The proposed method yields the lowest perplexity, and the common margin variant remains substantially better than \emph{Natural\,+\,BER-optimized} and \emph{FP8\,+\,BER-optimized} as the channel degrades, with the largest gaps in the noisy regime.
    At $1/\sigma^2=12$~dB under non-uniform quantization, for example, the perplexity of \emph{Natural\,+\,BER-optimized} reaches approximately $2.5\times10^4$, indicating severely degraded next-token prediction, whereas the proposed method achieves about $11$, only marginally above the clean reference, and the common margin variant about $52$.
    The FP-direct baseline degrades most sharply, since a channel error on a sign or exponent bit of the fixed FP8 format induces a large deviation in the reconstructed magnitude.

    Fig.~\ref{fig:Llama_ARC_M256} shows the corresponding ARC-Easy accuracies, which follow the same trend: the proposed method stays closest to the clean reference, achieving $0.54$ at $1/\sigma^2=12$~dB under non-uniform quantization, while \emph{Natural\,+\,BER-optimized} drops to $0.26$.
    These results demonstrate that the proposed framework improves the reliability of LLM weight storage without error correction or retraining.

    \section{Conclusion}
    \label{sec:conclusion}
    
    In this paper, we studied the storage design problem that arises when a continuous-valued operand is represented jointly across multiple low-order flash cells. 
    We formulated the joint design of quantization, index assignment, and multi-cell write/read margins under a reconstruction MSE criterion. 
    For the write/read margin subproblem, which is nonconvex because the joint transition probability takes a product form across cells, we derived a convex surrogate objective based on dominant single-cell error events and obtained a closed-form solution for cell-specific margins together with a common margin solution requiring only a scalar root search. 
    These components were integrated into an alternating optimization algorithm. 
    Experimental results on Gaussian source reconstruction, ResNet-18 image classification, and Llama 3.2-1B language modeling showed that the proposed joint design improves reconstruction quality and preserves downstream task performance without error correction or retraining, with the gains most pronounced in noisy channel regimes.

\appendices

    \section{Proof of Lemma~\ref{lem:MSE_decomp}}\label{appendix:proof_MSE_decomp}

    Let $m(Y)\triangleq\mathbb{E}[X\mid Y]$.
    Under the system model, $X$ and $\widehat{X}$ are conditionally independent given $Y$.
    Using $X-\widehat{X}=(X-m(Y))+(m(Y)-\widehat{X})$,
    the cross term vanishes:
    \begin{align*}
    &\mathbb{E}\!\left[
    (X-m(Y))(m(Y)-\widehat{X})
    \right]\\
    &\quad=
    \mathbb{E}\!\left[
    (m(Y)-\widehat{X})
    \mathbb{E}\!\left[
    X-m(Y)\mid Y,\widehat{X}
    \right]
    \right]\\
    &\quad=0.
    \end{align*}
    The first equality holds since $m(Y)-\widehat{X}$ is determined by $(Y,\widehat{X})$.
    The second follows from conditional independence, which gives $\mathbb{E}[X\mid Y,\widehat{X}]=m(Y)$.
    Expanding the squared error in~\eqref{eq:MSE} therefore yields
    \begin{align*}
    \operatorname{MSE}
    &=
    \mathbb{E}\!\left[(X-m(Y))^2\right] +
    \mathbb{E}\!\left[(m(Y)-\widehat{X})^2\right].
    \end{align*}
    
    To express the second term, note that
    $m(Y)=\tilde{x}_i$ when $Y=v_i$ and $\Pr(Y=v_i,\widehat{X}=v_j) = p_Y(v_i)P_{\pi(v_j)\mid\pi(v_i)}$.    
    Consequently,
    \begin{align*}
    J(\boldsymbol{\Delta},\pi,\mathbf{u},\mathbf{v}) & =\mathbb{E}\!\left[(m(Y)-\widehat{X})^2\right]\\
    &= \sum_{i=1}^{M}\sum_{j=1}^{M}
    \Pr(Y=v_i,\widehat{X}=v_j)
    (\tilde{x}_i-v_j)^2\\
    &=\sum_{i=1}^{M}p_Y(v_i)
    \sum_{j=1}^{M}
    P_{\pi(v_j)\mid\pi(v_i)}
    (\tilde{x}_i-v_j)^2
    \end{align*}

    \section{Proof of Proposition~\ref{prop:write_read_margins_opt_approx}}
    \label{appendix:proof_write_read}

    The proof proceeds in two steps.
    We first reindex $J(\boldsymbol{\Delta};\pi,\mathbf{u},\mathbf{v})$ over joint states and separate the part that does not depend on $\boldsymbol{\Delta}$, which brings out the excess distortion $\gamma_{\mathbf{s},\hat{\mathbf{s}}}-\gamma_{\mathbf{s},\mathbf{s}}$ as the weight attached to each transition.
    We then collect all terms of order $\mathcal{O}(\epsilon^2)$, leaving a sum over the transitions in which a single cell is misread.

    By \eqref{eq:prob_factor}, the joint transition probability factorizes across cells, and separating the cells in which $\mathbf{s}$ and $\hat{\mathbf{s}}$ differ gives
    \begin{align}
    P_{\hat{\mathbf{s}}\mid\mathbf{s}}
    = \left( \prod_{k \in \mathcal{E}(\mathbf{s},\hat{\mathbf{s}})} P_{\hat{s}_k \mid s_k}^{(k)} \right)
    \left( \prod_{k \notin \mathcal{E}(\mathbf{s},\hat{\mathbf{s}})} P_{s_k \mid s_k}^{(k)} \right).
    \label{eq:append_transition_prob}
    \end{align}
    When $|\mathcal{E}(\mathbf{s},\hat{\mathbf{s}})|=1$, i.e., $\mathcal{E}(\mathbf{s},\hat{\mathbf{s}})=\{{k'}\}$, \eqref{eq:append_transition_prob} becomes
    \begin{align}
    P_{\hat{\mathbf{s}}\mid\mathbf{s}}
    &= P_{\hat{s}_{k'}\mid s_{k'}}^{({k'})}
    \prod_{k\notin \mathcal{E}(\mathbf{s},\hat{\mathbf{s}})}
    \left(1-P_{s_k+1\mid s_k}^{(k)}-P_{s_k-1\mid s_k}^{(k)}\right) \nonumber \\
    &= P_{\hat{s}_{k'}\mid s_{k'}}^{({k'})}\left(1 - \mathcal{O}(\epsilon)\right)
    = P_{\hat{s}_{k'}\mid s_{k'}}^{({k'})} + \mathcal{O}(\epsilon^2),
    \label{eq:append_single_error}
    \end{align}
    where the second equality uses $P^{(k)}_{s_k \pm 1\mid s_k} = \mathcal{O}(\epsilon)$ and that $K$ is finite.
    If $|\mathcal{E}(\mathbf{s},\hat{\mathbf{s}})|\geq 2$, the first product in \eqref{eq:append_transition_prob} contains at least two $\mathcal{O}(\epsilon)$ factors while the second product is bounded above by one, so that
    \begin{align}
    P_{\hat{\mathbf{s}}\mid\mathbf{s}} = \mathcal{O}(\epsilon^2).
    \label{eq:append_multi_error}
    \end{align}

    We now expand $J(\boldsymbol{\Delta};\pi,\mathbf{u},\mathbf{v})$ in \eqref{eq:J_def} as
    \begin{align}
    & J(\boldsymbol{\Delta};\pi,\mathbf{u},\mathbf{v})\nonumber\\
    &= \sum_{i=1}^M p_Y(v_i) \sum_{j=1}^M P_{\pi(v_j)\mid\pi(v_i)} \gamma_{\pi(v_i),\pi(v_j)} \nonumber \\
    &= \sum_{\mathbf{s}\in[L]^K} p_Y\!\left(\pi^{-1}(\mathbf{s})\right) \sum_{\hat{\mathbf{s}}\in\mathcal{N}(\mathbf{s})} P_{\hat{\mathbf{s}}\mid\mathbf{s}} \, \gamma_{\mathbf{s},\hat{\mathbf{s}}} \nonumber \\
    &= \sum_{\mathbf{s}\in[L]^K} p_Y\!\left(\pi^{-1}(\mathbf{s})\right) \gamma_{\mathbf{s},\mathbf{s}} \nonumber \\
    & + \sum_{\mathbf{s}\in[L]^K} p_Y\!\left(\pi^{-1}(\mathbf{s})\right) \!\!\!\sum_{\hat{\mathbf{s}}\in\mathcal{N}(\mathbf{s})\setminus\{\mathbf{s}\}} \!\!\! P_{\hat{\mathbf{s}}\mid\mathbf{s}}\left(\gamma_{\mathbf{s},\hat{\mathbf{s}}}-\gamma_{\mathbf{s},\mathbf{s}}\right).
    \label{eq:append_expand1}
    \end{align}
    The first equality uses \eqref{eq:gamma_def} with $\tilde{x}_i-v_j = \mathbb{E}[X\mid Y=\pi^{-1}(\pi(v_i))]-\pi^{-1}(\pi(v_j))$.
    The second uses the bijection $\mathbf{s}=\pi(v_i)$, $\hat{\mathbf{s}}=\pi(v_j)$ together with $P_{\hat{\mathbf{s}}\mid\mathbf{s}}=0$ for $\hat{\mathbf{s}}\notin\mathcal{N}(\mathbf{s})$ under \eqref{eq:adjacent_approx}.
    In the last equality, we write $\gamma_{\mathbf{s},\hat{\mathbf{s}}}=\gamma_{\mathbf{s},\mathbf{s}}+(\gamma_{\mathbf{s},\hat{\mathbf{s}}}-\gamma_{\mathbf{s},\mathbf{s}})$ and separate the $\gamma_{\mathbf{s},\mathbf{s}}$ term using $\sum_{\hat{\mathbf{s}}\in\mathcal{N}(\mathbf{s})} P_{\hat{\mathbf{s}}\mid\mathbf{s}}=1$, while the diagonal term $\hat{\mathbf{s}}=\mathbf{s}$ drops out of the remaining sum since $\gamma_{\mathbf{s},\mathbf{s}}-\gamma_{\mathbf{s},\mathbf{s}}=0$.

    Since $\pi(\cdot)$ is a bijection and $\gamma_{\mathbf{s},\mathbf{s}} = (\tilde{x}_i-v_i)^2$ for $\mathbf{s}=\pi(v_i)$, the first term in \eqref{eq:append_expand1} equals $J_0(\mathbf{u},\mathbf{v})$ defined in \eqref{eq:J0_def} and is independent of $\boldsymbol{\Delta}$.
    Partitioning the inner sum of the second term by $|\mathcal{E}(\mathbf{s},\hat{\mathbf{s}})|$ gives
    \begin{align}
    &J(\boldsymbol{\Delta};\pi,\mathbf{u},\mathbf{v}) - J_0(\mathbf{u},\mathbf{v}) \nonumber \\
    &= \sum_{\mathbf{s}\in[L]^K} p_Y\!\left(\pi^{-1}(\mathbf{s})\right) \!\!\sum_{\substack{\hat{\mathbf{s}}\in\mathcal{N}(\mathbf{s}) \\ |\mathcal{E}(\mathbf{s},\hat{\mathbf{s}})|=1}}\!\! P_{\hat{\mathbf{s}}\mid\mathbf{s}}\left(\gamma_{\mathbf{s},\hat{\mathbf{s}}}-\gamma_{\mathbf{s},\mathbf{s}}\right) \nonumber \\
    &\quad + \sum_{\mathbf{s}\in[L]^K} p_Y\!\left(\pi^{-1}(\mathbf{s})\right) \!\!\sum_{\substack{\hat{\mathbf{s}}\in\mathcal{N}(\mathbf{s}) \\ |\mathcal{E}(\mathbf{s},\hat{\mathbf{s}})|\geq 2}}\!\! P_{\hat{\mathbf{s}}\mid\mathbf{s}}\left(\gamma_{\mathbf{s},\hat{\mathbf{s}}}-\gamma_{\mathbf{s},\mathbf{s}}\right) \nonumber \\
    &= \widetilde{J}(\boldsymbol{\Delta};\pi,\mathbf{u},\mathbf{v}) + \mathcal{O}(\epsilon^2).
    \label{eq:append_expand2}
    \end{align}
    In the last equality, by \eqref{eq:append_single_error} and \eqref{eq:adjacent_approx}, each $P_{\hat{\mathbf{s}}\mid\mathbf{s}}$ in the first sum equals $Q\big(\Delta^{(k')}_{s_{k'},\hat{s}_{k'}}/\sigma^{(k')}_{s_{k'}}\big)+\mathcal{O}(\epsilon^2)$, so the first sum equals $\widetilde{J}(\boldsymbol{\Delta};\pi,\mathbf{u},\mathbf{v})$ in \eqref{eq:single_cell_objective} up to an $\mathcal{O}(\epsilon^2)$ term.
    The second sum is $\mathcal{O}(\epsilon^2)$: each of its terms is $\mathcal{O}(\epsilon^2)$ by \eqref{eq:append_multi_error}, and the number of such terms is finite for fixed $K$ while $p_Y$ and $\gamma$ are bounded.
    Rearranging \eqref{eq:append_expand2} gives \eqref{eq:write_read_obj}, which completes the proof.

    \section{Proof of Theorem~\ref{thm:write_read_margins_opt}}\label{appendix:proof_write_read_KKT}

    As shown in Section~\ref{subsec:write_read_opt}, the objective \eqref{eq:modified_objective} is separable across cells, and the constraints $\|\boldsymbol{\Delta}^{(k)}\|_1\le W$ and $\boldsymbol{\Delta}^{(k)}\succeq \mathbf{0}$ likewise involve only $\boldsymbol{\Delta}^{(k)}$.
    The problem therefore decouples into $K$ independent subproblems, one per cell.
    Fix a cell and drop the superscript $(k)$.

    If $c_{i,j}=0$ for every $(i,j)\in\mathcal{A}$, the objective becomes zero and any feasible $\boldsymbol{\Delta}$ is optimal; this case is excluded by the assumption of Theorem~\ref{thm:write_read_margins_opt}, so $c_{i,j}>0$ for at least one $(i,j)\in\mathcal{A}$.
    Since $c_{i,j}\ge 0$ and $Q$ is convex on $[0,\infty)$, the subproblem is convex. 
    Slater's condition holds: setting $\Delta_{i,j}=W/[4(L-1)]$ for all $(i,j)\in\mathcal{A}$ gives $\|\boldsymbol{\Delta}\|_1=W/2<W$.
    The KKT conditions are therefore necessary and sufficient for optimality.

    With a multiplier $\lambda\ge 0$ for the budget constraint and multipliers $\nu_{i,j}\ge 0$ for the nonnegativity constraints, the Lagrangian is
    \begin{align}
    \mathcal{L}(\boldsymbol{\Delta},\lambda,\boldsymbol{\nu})
    &= \sum_{(i,j)\in\mathcal{A}} c_{i,j}\,Q\!\left(\frac{\Delta_{i,j}}{\sigma_i}\right)
    \nonumber \\
    &\quad + \lambda\!\left(\sum_{(i,j)\in\mathcal{A}}\Delta_{i,j}-W\right)
    - \sum_{(i,j)\in\mathcal{A}}\nu_{i,j}\Delta_{i,j}.
    \label{eq:lagrangian}
    \end{align}
    Using $Q'(x)=-\phi(x)$, the stationarity condition is
    \begin{align}
    -\frac{c_{i,j}}{\sigma_{i}}\,\phi\!\left(\frac{\Delta_{i,j}}{\sigma_{i}}\right)+\lambda-\nu_{i,j}=0
    \label{eq:kkt_stationarity}
    \end{align}
    for all $(i,j)\in\mathcal{A}$, and the complementary slackness conditions are $\nu_{i,j}\Delta_{i,j}=0$ and $\lambda(\|\boldsymbol{\Delta}\|_1-W)=0$.

    We first show that $\lambda>0$.
    If $\lambda=0$, then \eqref{eq:kkt_stationarity} gives $\nu_{i,j}=-c_{i,j}\phi(\Delta_{i,j}/\sigma_i)/\sigma_i\le0$, which together with $\nu_{i,j}\ge0$ forces $c_{i,j}\phi(\Delta_{i,j}/\sigma_i)=0$ for every $(i,j)\in\mathcal{A}$.
    Since $\phi$ is strictly positive, this requires $c_{i,j}=0$ for all $(i,j)\in\mathcal{A}$, contradicting the assumption.

    Given $\lambda>0$, we solve \eqref{eq:kkt_stationarity} for each transition. 
    If $\Delta_{i,j}>0$, complementary slackness gives $\nu_{i,j}=0$, and \eqref{eq:kkt_stationarity} reduces to
    \begin{align}
    \frac{c_{i,j}}{\sigma_i\sqrt{2\pi}}\,e^{-\Delta_{i,j}^2/2\sigma_i^2}=\lambda. \nonumber
    \end{align}
    Its left-hand side equals $c_{i,j}/(\sigma_i\sqrt{2\pi})$ at $\Delta_{i,j}=0$ and strictly decreases in $\Delta_{i,j}$.
    Hence a positive solution exists if and only if $c_{i,j}>\lambda\sigma_i\sqrt{2\pi}$, in which case taking logarithms yields $\Delta^\star_{i,j}=\sigma_i\sqrt{2\ln\!\big(c_{i,j}/(\lambda\sigma_i\sqrt{2\pi})\big)}$. 
    If $\Delta_{i,j}=0$, then \eqref{eq:kkt_stationarity} gives $\nu_{i,j}=\lambda-c_{i,j}/(\sigma_i\sqrt{2\pi})$, which is nonnegative if and only if $c_{i,j}\le\lambda\sigma_i\sqrt{2\pi}$. 
    Therefore, $\Delta^\star_{i,j}$ is the positive solution above if $c_{i,j}>\lambda\sigma_i\sqrt{2\pi}$, and $\Delta^\star_{i,j}=0$ if $c_{i,j}\le\lambda\sigma_i\sqrt{2\pi}$.

    Absorbing the constant $\sqrt{2\pi}$ into $\lambda$, the two cases combine into \eqref{eq:water_filling_sol}: if $c_{i,j}\le\lambda\sigma_i$, the logarithm in \eqref{eq:water_filling_sol} is nonpositive, so $[\,\cdot\,]_+$ yields $\Delta^\star_{i,j}=0$. 
    The case $c_{i,j}=0$, which satisfies $c_{i,j}\le\lambda\sigma_i$, is listed separately because the logarithm is undefined there.
    Restoring the superscript $(k)$ completes the proof.

    \section{Proof of Theorem~\ref{thm:shared_water_filling}}\label{appendix:proof_shared_KKT}

    As shown in Section~\ref{subsec:write_read_opt}, the common margin constraint \eqref{eq:shared_policy_constraint} reduces the objective to \eqref{eq:shared_objective} under the single budget constraint $\|\boldsymbol{\Delta}^{\mathrm{com}}\|_1\le W$.
    Unlike Theorem~\ref{thm:write_read_margins_opt}, the problem no longer decouples across cells, since every cell contributes to each common margin.

    If $c_{i,j}^{(k)}=0$ for every $k\in[K]$ and every $(i,j)\in\mathcal{A}$, the objective becomes zero and any feasible $\boldsymbol{\Delta}^{\mathrm{com}}$ is optimal; this case is excluded by the assumption of Theorem~\ref{thm:shared_water_filling}, so $c^{(k)}_{i,j}>0$ for at least one pair $(k,(i,j))$.
    As in the proof of Theorem~\ref{thm:write_read_margins_opt}, the problem is convex and Slater's condition holds, so the KKT conditions are necessary and sufficient for optimality.

    With a multiplier $\lambda\ge 0$ for the budget constraint and multipliers $\nu_{i,j}\ge 0$ for the nonnegativity constraints, the Lagrangian is
    \begin{align}
    \mathcal{L}(\boldsymbol{\Delta}^{\mathrm{com}},\lambda,\boldsymbol{\nu})
    &= \sum_{(i,j)\in\mathcal{A}}\sum_{k=1}^{K} c^{(k)}_{i,j}\,Q\!\left(\frac{\Delta^{\mathrm{com}}_{i,j}}{\sigma^{(k)}_{i}}\right)
    \nonumber\\
    &\quad + \lambda\!\left(\sum_{(i,j)\in\mathcal{A}}\Delta^{\mathrm{com}}_{i,j}-W\right)
    \nonumber\\  &\quad-\sum_{(i,j)\in\mathcal{A}}\nu_{i,j}\Delta^{\mathrm{com}}_{i,j}.
    \label{eq:lagrangian_shared}
    \end{align}
    Using $Q'(x)=-\phi(x)$, the stationarity condition is
    \begin{align}
    -\sum_{k=1}^{K}\frac{c^{(k)}_{i,j}}{\sigma^{(k)}_{i}}\,
    \phi\!\left(\frac{\Delta^{\mathrm{com}}_{i,j}}{\sigma^{(k)}_{i}}\right)
    +\lambda-\nu_{i,j}=0
    \label{eq:kkt_stationarity_shared}
    \end{align}
    for all $(i,j)\in\mathcal{A}$, and the complementary slackness conditions are $\nu_{i,j}\Delta^{\mathrm{com}}_{i,j}=0$ and $\lambda(\|\boldsymbol{\Delta}^{\mathrm{com}}\|_1-W)=0$.

    We first show that $\lambda>0$.
    If $\lambda=0$, then \eqref{eq:kkt_stationarity_shared} gives $\nu_{i,j}=-\sum_{k}c^{(k)}_{i,j}\phi(\Delta^{\mathrm{com}}_{i,j}/\sigma^{(k)}_{i})/\sigma^{(k)}_{i}\le0$, which together with $\nu_{i,j}\ge0$ forces $c^{(k)}_{i,j}\phi(\Delta^{\mathrm{com}}_{i,j}/\sigma^{(k)}_{i})=0$ for every $k$ and every $(i,j)\in\mathcal{A}$.
    Since $\phi$ is strictly positive, this requires $c^{(k)}_{i,j}=0$ for all $k$ and $(i,j)\in\mathcal{A}$, contradicting the assumption.

    Given $\lambda>0$, we solve \eqref{eq:kkt_stationarity_shared} for each transition.
    If $\Delta^{\mathrm{com}}_{i,j}>0$, complementary slackness gives $\nu_{i,j}=0$, and \eqref{eq:kkt_stationarity_shared} reduces to \eqref{eq:shared_active}.
    Since the left-hand side of \eqref{eq:shared_active} is strictly decreasing in $\Delta^{\mathrm{com}}_{i,j}$ for $c^{(k)}_{i,j}>0$, \eqref{eq:shared_active} has a unique positive solution if and only if $
    \lambda < \sum_{k}c^{(k)}_{i,j}/(\sigma^{(k)}_{i}\sqrt{2\pi})$.   

    If $\Delta^{\mathrm{com}}_{i,j}=0$, then \eqref{eq:kkt_stationarity_shared} gives $\nu_{i,j}=\lambda-\sum_{k}c^{(k)}_{i,j}/(\sigma^{(k)}_{i}\sqrt{2\pi})$, which is nonnegative if and only if $\lambda\ge\sum_{k}c^{(k)}_{i,j}/(\sigma^{(k)}_{i}\sqrt{2\pi})$.
    Therefore, $\Delta^{\mathrm{com}\star}_{i,j}$ is the positive solution of \eqref{eq:shared_active} if $\lambda<\sum_{k}c^{(k)}_{i,j}/(\sigma^{(k)}_{i}\sqrt{2\pi})$, and $\Delta^{\mathrm{com}\star}_{i,j}=0$ otherwise.

    Finally, when $\sigma^{(k)}_i=\sigma$ for all $i$ and $k$, \eqref{eq:shared_active} reduces to
    \begin{align}
    \frac{\bar{c}_{i,j}}{\sigma\sqrt{2\pi}}\exp\!\left(-\frac{(\Delta^{\mathrm{com}}_{i,j})^2}{2\sigma^2}\right)=\lambda, \nonumber
    \end{align}
    and taking logarithms yields \eqref{eq:shared_homog_sol} when $\bar{c}_{i,j}>0$.

    \bibliographystyle{IEEEtran}
    \bibliography{abrv,mybib}

\end{document}